\documentclass[aps,preprintnumbers,nofootinbib,nobibnotes,floatfix]{revtex4}
\usepackage{enumitem}  
\usepackage{amssymb,bm,graphicx,wrapfig}
\usepackage{amsmath,bbold,ulem}
\usepackage{dsfont}
\usepackage{slashed}
\usepackage[dvipsnames]{xcolor}
\usepackage[utf8]{inputenc}
\usepackage{wasysym,hyperref}
\usepackage{float}
\usepackage{extarrows}
\usepackage{caption}

\newcommand{\be}{\begin{equation}}
\newcommand{\ee}{\end{equation}}
\newcommand{\ba}{\begin{eqnarray}}
\newcommand{\ea}{\end{eqnarray}}
\newcommand{\bsub}{\begin{subequations}}
\newcommand{\esub}{\end{subequations}}

\allowdisplaybreaks

\makeatletter
\def\@email#1#2{%
  \endgroup
  \@AF@join{#1\href{mailto:#2}{\nolinkurl{#2}}}%
}
\makeatother

\begin{document}
\title{Helicity Quasi Parton Distribution Functions in Covariant Quark Models}
\author{H.~Sullivan$^1$}

\author{A.~Tandogan$^2$}

\affiliation{
$^1$ Department of Physics, University of Connecticut,
Storrs, CT 06269-3046, U.S.A.\\
$^2$ Department of Physics, University of Connecticut,
Hartford, CT 06103, U.S.A.
}
\begin{abstract}
Extracting the polarized sea from lattice QCD requires understanding how nucleon boosts affect helicity quasi parton distribution functions (QPDFs), particularly where the antiquark distributions are small. We study this dependence in general Lorentz-invariant quark models without gauge degrees of freedom, with explicit calculations in the covariant parton model (CPM). The model takes helicity parton distributions functions (PDFs) as input, allowing us to examine how the same quark and antiquark distributions appear in QPDFs at different velocities. For $v<1$, the polarized sea flavor asymmetry receives a quark contribution in the antiquark region. For the input considered, this contribution can reverse the sign of the asymmetry for $\Gamma=\gamma^0\gamma_5$, while it enhances the positive asymmetry for $\Gamma=\gamma^3\gamma_5$. Thus, QPDF asymmetries can differ substantially even when they approach the same sea asymmetry as $v\to 1$. Analytical results for the support and small-$x_v$ behavior show that removing the quark contribution at smaller position $x_v$ requires larger nucleon boosts, where $x_v$ is the frame-dependent Fourier variable. We also derive the axial-charge sum rules for both choices of $\Gamma$ with a common normalization and compare numerical results with a lattice QCD calculation in the isovector helicity channel.
\end{abstract}

\maketitle

\section{Introduction}

Quarks and gluons contribute to nucleon spin through
their intrinsic spin and orbital motion \cite{Jaffe:1989jz}.
Helicity parton distribution functions (PDFs) describe the
longitudinal polarization of these constituents as a function
of their momentum fraction. The quark helicity distribution
$g_1^q(x)=\Delta q(x)$ measures the difference between the
distributions of quarks whose helicities are aligned with
that of the nucleon and those whose helicities are oppositely
aligned. Studying quark and antiquark distributions separately
is necessary to determine how the polarized sea contributes
to the nucleon spin.
The experimental and theoretical background is reviewed
in Refs.~\cite{Anselmino:1994gn,Aidala:2012mv,Deur:2018roz}.

Experimental information on the longitudinal spin structure
of the nucleon comes from polarized deep-inelastic scattering
(DIS), which was first studied at SLAC
\cite{Alguard:1976dis}. The subsequent EMC measurement
extended the accessible range toward smaller $x$ and
indicated a much smaller quark spin contribution than
expected in simple quark models \cite{EMC:1988spin}.
QCD analyses of polarized DIS data provided early
next-to-leading-order (NLO) determinations of helicity PDFs
\cite{GRSV:1996helicity}. With the inclusion of polarized
proton-proton measurements at RHIC, global analyses gained
additional sensitivity to gluon polarization and to the
separation of quark and antiquark distributions
\cite{DSSV:2008helicity,Nocera:2014gqa}.
Inclusive DIS analyses incorporating high-precision
Jefferson Lab measurements provided further constraints
on the quark helicity distributions \cite{Sato:2016tuz}.
Recent determinations include QCD corrections at
next-to-next-to-leading order (NNLO)
\cite{Borsa:2024mss,MAP:2024helicity,NNPDF:2025helicity}.

The flavor dependence of the polarized light antiquark sea
can be studied through the difference
$g_1^{\bar u}(x)-g_1^{\bar d}(x)$.
A nonzero asymmetry was predicted in the chiral quark-soliton
model \cite{Diakonov:1996sr} and subsequently studied in
Refs.~\cite{Dressler:1999zg,Goeke:2000ym}.
Since inclusive electromagnetic DIS cannot separate quark
and antiquark helicity distributions by itself, flavor
information was obtained from semi-inclusive measurements
with identified hadrons at HERMES \cite{HERMES:2004sea}
and COMPASS \cite{COMPASS:2010helicity}.
At RHIC, measurements of $W^\pm$ production provided
access to the polarized sea without the need for hadron
fragmentation functions \cite{STAR:2014w}.
The STAR results give evidence for
$g_1^{\bar u}>g_1^{\bar d}$ in the region
$0.05<x<0.25$ \cite{STAR:2018fty}, and their impact on
the extracted sea asymmetry has been studied in global
analyses \cite{Cocuzza:2022jye}.

A determination of helicity PDFs from QCD would provide
an independent test of these phenomenological extractions.
PDFs are defined in terms of nonlocal operators with
lightlike separations, which prevents their direct
evaluation in Euclidean lattice QCD.
Quasi parton distribution functions (QPDFs)
\cite{Ji:2013dva} provide access to the momentum-fraction
dependence through equal-time spatial correlations in a
moving nucleon.
Their relation to light-cone PDFs is formulated in
large-momentum effective field theory \cite{Ji:2014gla}
and involves perturbative matching, calculated at one loop
for helicity distributions in Ref.~\cite{Xiong:2013bka}.
There are also corrections suppressed by powers of the
nucleon momentum.

Early lattice calculations of helicity QPDFs were reported
in Ref.~\cite{Chen:2016utp}, and a nonperturbative
renormalization prescription for the nonlocal operators,
including those defining helicity QPDFs, was developed
in Ref.~\cite{Alexandrou:2017huk}.
Calculations at physical pion masses followed
\cite{Alexandrou:2018pbm,Lin:2018qky}.
The calculation of Ref.~\cite{Lin:2018qky} also
found an antiquark flavor asymmetry compatible with
$g_1^{\bar u}>g_1^{\bar d}$.
Further studies have addressed systematic uncertainties
\cite{Alexandrou:2019lfo}, the extrapolation to the
continuum limit \cite{Holligan:2024helicity}, and NNLO
matching \cite{Gao:2026helicity}.
The extraction requires control of operator renormalization
and excited-state contamination, as well as the effects of
the limited range of spatial separations available for the
Fourier transform. The accessible nucleon momenta also
restrict the region in which power corrections can be
controlled, and the reconstruction is particularly
difficult near zero momentum fraction.
Reviews of these methods and their uncertainties can be
found in Refs.~\cite{Cichy:2018mum,Ji:2020ect}.

It is useful to study QPDFs in quark models, where both
the QPDFs and the corresponding light-cone PDFs can be
calculated within the same framework. Owing to the simpler
dynamics, their difference can be studied over the full
momentum-fraction range, including its dependence on the
nucleon momentum.
Helicity QPDFs have been investigated in the diquark
spectator model \cite{Gamberg:2014zwa} and in the chiral
quark-soliton model \cite{Son:2022qro}.
These studies show that the momentum needed to approximate
a PDF depends on the momentum fraction and on the
distribution under consideration.

In our unpolarized study \cite{Aslan:2026mih}, we formulated
QPDFs in terms of Lorentz-invariant quark amplitudes and
used the covariant parton model (CPM) for explicit
calculations. In this work, we apply this framework to study how
the helicity QPDFs of individual quark and antiquark
flavors approach their PDF limits as the nucleon boost
increases.
In the CPM, the quark contribution extends into the
antiquark region at $v<1$, where $v$ denotes the nucleon
velocity. The polarized sea QPDF asymmetry therefore
contains both quark and antiquark flavor differences.
Helicity PDFs describe differences of polarized densities
and can have either sign, so these contributions may
reinforce or cancel one another.

We consider the two Dirac structures
$\Gamma=\gamma^0\gamma_5$ and $\gamma^3\gamma_5$, which
recover the same helicity PDF in the model limit $v\to1$
but generally give different QPDFs at $v<1$.
For longitudinal polarization, the two projections select
different components of the boosted spin vector, giving
different velocity factors in the first moments.
The normalization convention determines how these factors
are included in the definitions \cite{Bhattacharya:2021boh}.
The axial-charge sum rules provide a check of this
normalization, although satisfying them does not determine
the agreement with the PDF at a given momentum fraction.

The first part of this work is devoted to helicity QPDFs
in a class of quark models without explicit gauge degrees
of freedom. We derive their amplitude expressions,
establish the PDF limit, and obtain the axial-charge
sum rules.
This discussion assumes that the models respect Lorentz
symmetry and that any regularization or renormalization
needed to define their amplitudes preserves this symmetry.
For explicit calculations, we then use the CPM, in which
partons are on-shell and their intrinsic motion is treated
covariantly
\cite{Zavada:1996kp,Zavada:2001bq,Aslan:2022kmd}.
In this model, the input helicity PDFs determine the
polarized covariant functions and hence the QPDFs at a
fixed scale. We will derive analytical results for their
support and small-$x_v$ behavior, where $x_v$ denotes
the Fourier variable of the QPDF.
The small-$x$ behavior of helicity PDFs has been studied
in QCD through helicity evolution equations
\cite{Kovchegov:2015pbl,Cougoulic:2022gbk}.
We determine analytically how the assumed PDF behavior
enters the leading QPDF terms and their velocity dependence.

We present numerical results using the BDSSV24-NLO
helicity PDFs \cite{Borsa:2024mss}, compare the two axial
projections for quark and antiquark flavors, and examine
the isovector distribution alongside lattice results.
For the polarized sea flavor asymmetry, we find that the
quark contribution can reverse the sign for the temporal
projection, whereas the spatial projection gives an
enhancement for the input considered.
The input sea asymmetry is held fixed in this comparison,
so the changes arise from its QPDF representation at
$v<1$ and depend on the boost and the axial projection.
We also study this dependence in the small-$x_v$ region,
where lattice reconstructions have limited resolving power.

The paper is organized as follows. In Sec.~II we present
the general amplitude expressions, the PDF limit, and the
sum rules, followed by the CPM expressions and their
support properties in Sec.~III. Section~IV is devoted to
the small-$x_v$ behavior and the CPM sum rules.
The numerical results, the comparison with lattice QCD,
and the polarized sea flavor asymmetry are discussed in
Sec.~V. We conclude in Sec.~VI.

\section{Helicity QPDF\lowercase{s} in General Quark Models}

In this section, we discuss helicity QPDFs in a general quark
model framework. We assume that the models respect Lorentz
invariance and that any regularization or renormalization needed
to define the model preserves this symmetry.

\subsection{Definitions and Amplitude Expressions}

Our notation and definitions follow Ref.~\cite{Aslan:2026mih}.
The helicity QPDFs are denoted by $\Delta D^{a}(x_v,\Gamma,v)$, where
$a=q,\bar q$ and $\Gamma=\gamma^0\gamma_5$ or $\gamma^3\gamma_5$.
The two choices give the same helicity PDF $g_1^a(x)$
in the limit $v\to1$, while for $v<1$ the corresponding
QPDFs generally differ.

We use the metric $g^{\mu\nu}=\operatorname{diag}(1,-1,-1,-1)$
and light-cone components $a^\pm=(a^0\pm a^3)/\sqrt{2}$.
We consider nucleon motion in the positive $z$ direction,
with $0<v<1$.
The nucleon momentum is $P^\mu=(P^0,0,0,P_z)$, with
$P_z=P^3$ and $v=P_z/P^0$. For PDFs, $x=k^+/P^+$ is the
light-cone momentum fraction. For QPDFs, we use the frame-dependent
Fourier variable $x_v=k^3/P_z$. For $v<1$, this variable does not
have the same partonic interpretation as $x$.

To describe the frame dependence of QPDFs, we use the nucleon velocity
$v$ rather than the longitudinal momentum $P_z$. This parametrization
was used in the chiral quark-soliton calculation of PDFs
\cite{Diakonov:1997vc} and subsequently for QPDFs \cite{Son:2019ghf}.
The same convention was used in our unpolarized study
\cite{Aslan:2026mih}. The two variables are related by
\begin{eqnarray}
v&=&\frac{P_z}{\sqrt{M^2+P_z^2}}, \qquad P_z=\frac{Mv}{\sqrt{1-v^2}}.
\end{eqnarray}
For the model expressions considered here, velocity is the more
convenient variable. The infinite-momentum limit is obtained by taking
$v\to1$.

For longitudinal polarization, boosting the rest-frame spin vector
$S^\mu_{\mathrm{rest}}=(0,0,0,\lambda)$
along the $z$ direction gives
\begin{eqnarray}
S^\mu&=&\frac{\lambda}{M}(P_z,0,0,P^0), \qquad \lambda=\pm1, \qquad P\cdot S=0,\qquad S^2=-1, \label{eq:spin}
\end{eqnarray}
where $M$ is the nucleon mass.

We write the helicity PDF and QPDFs in terms of the fully
unintegrated quark correlator $\Phi^q(k,P,S)$
\cite{Mulders:1995dh}. This correlator is the Fourier transform of
a nucleon matrix element of two quark fields. Here $k$ is the quark
four-momentum,
while $P$ and $S$ denote the nucleon momentum and polarization.
The light-cone helicity PDF is then written as
\begin{eqnarray}
g_1^q(x)&=&\frac{1}{2\lambda P^+} \int \mathrm{d}^4k\, \operatorname{tr}\!\left[ \Phi^q(k,P,S)\gamma^+\gamma_5 \right] \delta\!\left(x-\frac{k^+}{P^+}\right). \label{eq:lc-definition}
\end{eqnarray}
The helicity QPDFs are defined by
\begin{eqnarray}
\Delta D^q(x_v,\Gamma,v)&=&\frac{1}{2\lambda P_z} \int \mathrm{d}^4k\, \operatorname{tr}\!\left[ \Phi^q(k,P,S)\Gamma \right] \delta\!\left(x_v-\frac{k^3}{P_z}\right). \label{eq:quasi-definition}
\end{eqnarray}
We use the same normalization for both choices of $\Gamma$.
In Ref.~\cite{Bhattacharya:2021boh}, the $\gamma^3\gamma_5$
definition differs from ours by an additional factor $P_z/P^0=v$.
With this factor, its first moment agrees with that of the
light-cone helicity PDF. The factor compensates the different
longitudinal spin-vector components. Here we retain the common
normalization and derive the corresponding sum rules in
Sec.~\ref{sec:sum-rules}.

The antiquark distributions are related to the quark distributions by
\begin{eqnarray}
g_1^{\bar q}(x)&=&g_1^q(-x), \label{eq:helicity-pdf-crossing}
\end{eqnarray}
\begin{eqnarray}
\Delta D^{\bar q}(x_v,\Gamma,v) &=&\Delta D^q(-x_v,\Gamma,v). \label{eq:helicity-quasi-crossing}
\end{eqnarray}
These relations have a plus sign for helicity distributions, in contrast
to the unpolarized case.

In quark models, the correlator is decomposed into Dirac
structures constructed from $P$, $k$, and $S$. Their coefficients
are Lorentz-invariant amplitudes $A_i^q(P\cdot k,k^2)$ and contain
the model-dependent information. In QCD, an independent
four-vector specifying the gauge-link direction allows additional
structures and invariant arguments. The general decomposition
for a spin-$1/2$ hadron contains 32 amplitudes, consisting of
12 amplitudes $A_i^q$ and 20 amplitudes $B_i^q$ \cite{Goeke:2005hb}.
The latter multiply the additional structures associated with
the gauge-link direction.

In the quark models considered here, there are no explicit gauge
fields, and the Wilson line is absent. The $B_i^q$ amplitudes
therefore do not appear. In models without gauge degrees of freedom, time-reversal invariance also eliminates
the T-odd amplitudes $A_4^q$, $A_5^q$, and $A_{12}^q$, leaving nine
independent T-even amplitudes.
 
Only $A_6^q$, $A_7^q$, and $A_8^q$ contribute to the
axial-vector trace relevant for helicity distributions.
\begin{eqnarray}
T^\mu(k)&\equiv& \operatorname{tr}\!\left[\Phi^q(k,P,S)\gamma^\mu\gamma_5\right] =-4\left[ MS^\mu A_6^q+ \frac{k\cdot S}{M}\left(P^\mu A_7^q+k^\mu A_8^q\right) \right]. \label{eq:trace}
\end{eqnarray}

For longitudinal polarization, the contraction $k\cdot S$
is related to the variables in the PDF and QPDF definitions by
\begin{eqnarray}
k\cdot S&=&\frac{\lambda}{M}(P\cdot k-M^2x), \qquad k^+=xP^+, \label{eq:lc-spin-contraction}
\end{eqnarray}
\begin{eqnarray}
k\cdot S&=&\frac{\lambda v}{M}(P\cdot k-M^2x_v), \qquad k^3=x_vP_z. \label{eq:quasi-spin-contraction}
\end{eqnarray}
Using this contraction in the axial-vector trace, we obtain the
following amplitude representation of the helicity PDF
\begin{eqnarray}
g_1^q(x)&=&2\int \mathrm{d}^4k\, \left[ -A_6^q-\frac{P\cdot k-M^2x}{M^2} \left(A_7^q+xA_8^q\right) \right] \delta\!\left(x-\frac{k^+}{P^+}\right), \label{eq:lc-amplitudes}
\end{eqnarray}
and the QPDFs for the two choices of $\Gamma$ are given by
\begin{eqnarray}
\Delta D^q(x_v,\gamma^0\gamma_5,v) &=&2\int \mathrm{d}^4k\, \left[ -A_6^q-\frac{P\cdot k-M^2x_v}{M^2} \left(A_7^q+\frac{k^0}{P^0}A_8^q\right) \right] \delta\!\left(x_v-\frac{k^3}{P_z}\right), \label{eq:quasi0-amplitudes}
\end{eqnarray}
\begin{eqnarray}
\Delta D^q(x_v,\gamma^3\gamma_5,v) &=&\frac{2}{v}\int \mathrm{d}^4k\, \left[ -A_6^q-v^2\frac{P\cdot k-M^2x_v}{M^2} \left(A_7^q+x_vA_8^q\right) \right] \delta\!\left(x_v-\frac{k^3}{P_z}\right). \label{eq:quasi3-amplitudes}
\end{eqnarray}

For $v<1$, the difference between the two choices can be
displayed explicitly by combining the amplitude expressions.
\begin{eqnarray}
\Delta D^q(x_v,\gamma^0\gamma_5,v) -v\Delta D^q(x_v,\gamma^3\gamma_5,v) &=&-2(1-v^2)\int\mathrm{d}^4k\, \left(\frac{P\cdot k}{M^2}-x_v\right) \left[A_7^q+\frac{P\cdot k}{M^2}A_8^q\right] \delta\!\left(x_v-\frac{k^3}{P_z}\right). \label{eq:helicity-quasi-difference}
\end{eqnarray}
Once the relative normalization is accounted for, the difference
contains an explicit factor $1-v^2$ and vanishes in the
infinite-momentum limit. Which of the two choices lies closer to
the PDF for $v<1$ is a separate question, which we take up in
Sec.~\ref{sec:comparison-gamma}.

To take the limit, we express $P$ and $k$ through a common
longitudinal boost from the nucleon rest frame. The amplitudes
and the quantities $\mathrm{d}^4k$, $P\cdot k$, and $k^2$ are
invariant under this boost. With the rest-frame integration
variables held fixed, the dependence on $v$ enters through the
factors multiplying the amplitudes and the delta function.

For $k^3=x_vP_z$, the following relations hold.
\begin{eqnarray}
\frac{k^+}{P^+} &=&v x_v+(1-v)\frac{P\cdot k}{M^2}, \qquad \frac{k^0}{P^0}=v^2x_v+(1-v^2)\frac{P\cdot k}{M^2}. \label{eq:helicity-limit-ratios}
\end{eqnarray}
Taking $v\to1$, both ratios approach $x_v$, which coincides with
$x$ in this limit. We therefore recover the delta function of
the light-cone PDF from that in the QPDF definition.
For $\Gamma=\gamma^0\gamma_5$, the coefficient $k^0/P^0$
multiplying $A_8^q$ approaches $x$.
For $\Gamma=\gamma^3\gamma_5$, the factors $1/v$ and $v^2$
approach unity. In both cases, the amplitude expression reduces
to that of the helicity PDF. The limit is taken at fixed nonzero $x$,
\begin{eqnarray}
\lim_{v\to1}\Delta D^q(x,\gamma^0\gamma_5,v) &=&\lim_{v\to1}\Delta D^q(x,\gamma^3\gamma_5,v) =g_1^q(x). \label{eq:helicity-pdf-limit}
\end{eqnarray}

\subsection{Sum Rules}
\label{sec:sum-rules}

Sum rules relate moments of parton distributions to matrix
elements of local operators. The flavor axial charge $g_A^q$
is defined through the forward matrix element of the local
axial current,
\begin{eqnarray}
\langle P,S|\bar\psi_q(0)\gamma^\mu\gamma_5\psi_q(0)|P,S\rangle&=&2MS^\mu g_A^q.
\label{eq:axial-current}
\end{eqnarray}
The first moment of the light-cone helicity PDF satisfies
\begin{eqnarray}
g_A^q&=&\int_{-1}^{1}\mathrm{d}x\,g_1^q(x)=\int_0^1\mathrm{d}x\,\left[g_1^q(x)+g_1^{\bar q}(x)\right],
\label{eq:axial-charge}
\end{eqnarray}
where $g_1^q(-x)=g_1^{\bar q}(x)$ for $0<x<1$.

The amplitude representation permits an evaluation without choosing
a specific quark model. We use Lorentz covariance to write
\begin{eqnarray}
\int\mathrm{d}^4k\,k^\nu A_7^q&=&C_7^qP^\nu,
\label{eq:a7-vector}
\end{eqnarray}
\begin{eqnarray}
\int\mathrm{d}^4k\,k^\mu k^\nu A_8^q&=&C_8^qg^{\mu\nu}+D_8^qP^\mu P^\nu,
\label{eq:a8-tensor}
\end{eqnarray}
where the coefficients are Lorentz scalars. The coefficients $C_7^q$ and $D_8^q$ can be nonzero. However, after contraction with the spin vector, their contributions to the axial-vector trace are proportional to $P\cdot S$ and drop pur because $P\cdot S =0$. The remaining tensor contraction gives $C_8^q S^\mu$. These integrals are
assumed to exist, with Lorentz-invariant regularization or
renormalization where needed. Contracting with the spin vector,
the condition $P\cdot S=0$ eliminates the $A_7^q$ contribution
and the term proportional to $D_8^q$. The remaining tensor
contraction gives $C_8^qS^\mu$. With
$I_6^q\equiv\int\mathrm{d}^4k\,A_6^q$, the integrated trace becomes
\begin{eqnarray}
\int\mathrm{d}^4k\,T^\mu(k)&=&-4MS^\mu\left(I_6^q+\frac{C_8^q}{M^2}\right).
\label{eq:integrated-trace}
\end{eqnarray}
Using $MS^+=\lambda P^+$ in the light-cone projection gives
\begin{eqnarray}
g_A^q&=&-2\left(I_6^q+\frac{C_8^q}{M^2}\right).
\label{eq:lc-first-moment}
\end{eqnarray}
Thus, the integrated trace has the form $2MS^\mu g_A^q$,
in agreement with Eq.~\eqref{eq:axial-current}.

We next evaluate the first moments of the helicity QPDFs.
Integration over $x_v$ removes the delta function in
Eq.~\eqref{eq:quasi-definition}, so that both projections are
determined by the same local axial current. With the common
normalization used in the QPDF definitions, we obtain
\begin{eqnarray}
\int_{-\infty}^{\infty}\mathrm{d}x_v\,\Delta D^q(x_v,\gamma^0\gamma_5,v)&=&v\int_{-\infty}^{\infty}\mathrm{d}x_v\,\Delta D^q(x_v,\gamma^3\gamma_5,v)=\int_{-1}^{1}\mathrm{d}x\,g_1^q(x)=g_A^q.
\label{eq:helicity-sum-rules}
\end{eqnarray}
For $v<1$, the temporal projection has a velocity-independent
first moment, while the spatial projection contains a factor
$1/v$. This follows from the longitudinal spin-vector components
$MS^0=\lambda P_z$ and $MS^3=\lambda P^0$, together with the
common normalization in the QPDF definitions.

The placement of the factor $1/v$ is reversed relative to the
unpolarized sum rules in Ref.~\cite{Aslan:2026mih} because
the vector-current matrix element is proportional to $P^\mu$,
whereas the axial-current matrix element is proportional to
$MS^\mu$. The velocity factors reflect the different components
of these matrix elements, while the axial charge itself is
independent of the nucleon velocity. For the $u-d$ flavor combination, $g_A=g_A^u-g_A^d$
is the isovector axial charge entering the Bjorken sum rule.

These sum rules involve integrals over the full QPDF support,
including regions outside the PDF support.

\section{Helicity QPDF\lowercase{s} in the Covariant Parton Model}

We now apply the general expressions derived in Sec.~II to
the covariant parton model (CPM), a systematic extension of
Feynman's parton model concept
\cite{Feynman:1969ej,Feynman:1973xc}
to the description of the partonic structure of hadrons~\cite{
Zavada:1996kp,Zavada:2001bq,Zavada:2002uz,Efremov:2004tz,
Zavada:2007ww,Efremov:2009ze,DAlesio:2009cps,Zavada:2009ska,
Efremov:2009vb,Efremov:2010mt,Zavada:2011cv,Zavada:2013ola,
Zavada:2015gaa,Bastami:2020rxn,Aslan:2022wqc,Aslan:2022kmd}.
The CPM permits an explicit separation of the quark and
antiquark contributions to the helicity QPDFs.

\subsection{Amplitudes and PDFs}

In the CPM, partons are free and on-shell in any frame.
The covariant momentum distributions depend on $P\cdot k$,
which becomes $Mk^0$ in the nucleon rest frame. The polarized
function $\Delta\mathcal{G}^q(P\cdot k)$ describes the difference
between momentum distributions of quarks with spin parallel
and antiparallel to the nucleon spin, and consequently can have either sign.

We neglect current quark masses and work in the limit
$m_q\to0$. In the CPM, this gives $A_6^q=A_7^q=0$,
so that only $A_8^q$ contributes to the helicity distributions.
\begin{eqnarray}
A_6^q(P\cdot k,k^2)&=&A_7^q(P\cdot k,k^2)=0,\nonumber
\end{eqnarray}
\begin{eqnarray}
A_8^q(P\cdot k,k^2)&=&\frac{M^3}{P\cdot k}\,\delta(k^2)\,\Theta_{\mathrm{kin}}(P\cdot k)\,\Delta\mathcal{G}^q(P\cdot k).
\label{eq:amplitude-exp}
\end{eqnarray}
The kinematic functions are the same as in the unpolarized
case~\cite{Aslan:2026mih},
\begin{eqnarray}
\Theta_{\mathrm{kin}}(P\cdot k)&=&\Theta_{\mathrm{kin}}^{(+)}(P\cdot k)+\Theta_{\mathrm{kin}}^{(-)}(P\cdot k),\nonumber
\end{eqnarray}
\begin{eqnarray}
\Theta_{\mathrm{kin}}^{(\pm)}(P\cdot k)&=&\Theta(\pm P\cdot k)\,\Theta\!\left((P\mp k)^2\right).
\label{eq:cpm-kinematic-functions}
\end{eqnarray}
These functions specify the positive- and negative-energy
contributions and restrict the allowed quark momenta.

For $0<x<1$, only the positive-energy contribution enters.
Inserting Eq.~\eqref{eq:amplitude-exp} into
Eq.~\eqref{eq:lc-amplitudes} and carrying out the energy
and angular integrations gives
\begin{eqnarray}
g_1^q(x)&=&2\pi xM^2\int_{Mx/2}^{M/2}\mathrm{d}k\,\left(\frac{Mx}{k}-1\right)\Delta\mathcal{G}^q(Mk),
\label{eq:one-D-PDF}
\end{eqnarray}
where $k=|\boldsymbol{k}|$ in the nucleon rest frame.
The lower integration limit follows from the light-cone
delta function, while the upper limit follows from the
kinematic step function.

For $0<P\cdot k<M^2/2$, the covariant distribution can be
reconstructed from the helicity PDF.
$\Delta\mathcal{G}^q(P\cdot k)$ vanishes at
$P\cdot k=M^2/2$, we invert Eq.~\eqref{eq:one-D-PDF} to obtain \cite{Aslan:2022wqc}
\begin{eqnarray}
\Delta\mathcal{G}^q(P\cdot k)&=&\frac{M}{4\pi(P\cdot k)^2}\int_{\frac{2P\cdot k}{M^2}}^1\mathrm{d}t\,t^2\frac{\mathrm{d}^2}{\mathrm{d}t^2}\left(\frac{g_1^q(t)}{t}\right).
\label{eq:PDF-to-H}
\end{eqnarray}
At a fixed scale, the input helicity PDF therefore determines
the polarized covariant distribution
$\Delta\mathcal{G}^q(P\cdot k)$. The same reconstruction applies
to antiquarks with $q$ replaced by $\bar q$. Within the CPM,
these functions determine both helicity QPDFs derived in
Sec.~\ref{sec:cpm-qpdfs}. Their dependence on $v$ and on the
choice of $\Gamma$ then follows from the model expressions.

\subsection{Expressions and Support Properties}
\label{sec:cpm-qpdfs}

The two terms $\Theta_{\mathrm{kin}}^{(+)}$ and
$\Theta_{\mathrm{kin}}^{(-)}$ give the contributions
$\Delta D_+^q$ and $\Delta D_-^q$, respectively,
\begin{eqnarray}
\Delta D^q(x_v,\Gamma,v)&=&\Delta D_+^q(x_v,\Gamma,v)+\Delta D_-^q(x_v,\Gamma,v),\nonumber
\end{eqnarray}
\begin{eqnarray}
\Delta D_-^q(x_v,\Gamma,v)&=&\Delta D_+^{\bar q}(-x_v,\Gamma,v).
\label{eq:cpm-quark-antiquark}
\end{eqnarray}
Here $\Delta D_+^q$ and $\Delta D_+^{\bar q}$ are determined
by $\Delta\mathcal{G}^q(P\cdot k)$ and
$\Delta\mathcal{G}^{\bar q}(P\cdot k)$, respectively,
evaluated for $P\cdot k>0$. With the antiquark distribution
defined by the same inversion formula as the quark distribution,
the continuation used in Eq.~\eqref{eq:amplitude-exp} is
$\Delta\mathcal{G}^q(-P\cdot k)
=-\Delta\mathcal{G}^{\bar q}(P\cdot k)$ for $P\cdot k>0$.
The minus sign compensates the change of sign of
$1/(P\cdot k)$, so that the antiquark contribution enters
Eq.~\eqref{eq:cpm-quark-antiquark} with a plus sign.

To obtain the positive-energy contributions, we insert
Eq.~\eqref{eq:amplitude-exp} into
Eqs.~\eqref{eq:quasi0-amplitudes}
and~\eqref{eq:quasi3-amplitudes}.
We evaluate the momentum integrals using rest-frame variables.
The energy and angular integrations then give
\begin{eqnarray}
\Delta D_+^a(x_v,\gamma^0\gamma_5,v)&=&2\pi vM^2\int_{L_+(x_v,v)}^{M/2}\mathrm{d}k\,\left(\frac{Mx_v}{k}-1\right)\left[v^2x_v+(1-v^2)\frac{k}{M}\right]\Delta\mathcal{G}^a(Mk),
\label{eq:one-D-gamma0gamma5}
\end{eqnarray}
\begin{eqnarray}
\Delta D_+^a(x_v,\gamma^3\gamma_5,v)&=&2\pi x_vv^2M^2\int_{L_+(x_v,v)}^{M/2}\mathrm{d}k\,\left(\frac{Mx_v}{k}-1\right)\Delta\mathcal{G}^a(Mk),
\label{eq:one-D-gamma3gamma5}
\end{eqnarray}
where $a=q,\bar q$ and $k=|\boldsymbol{k}|$.
For $0<v<1$ and $x_v\ne0$, the lower integration limits are
\begin{eqnarray}
L_+(x_v,v)&=&\frac{v|x_v|M}{1+v\,\operatorname{sign}(x_v)},\nonumber
\end{eqnarray}
\begin{eqnarray}
L_-(x_v,v)&=&L_+(-x_v,v)=\frac{v|x_v|M}{1-v\,\operatorname{sign}(x_v)}.
\label{eq:lower-bound}
\end{eqnarray}
Each contribution is zero when its lower limit is greater
than $M/2$. The contribution $\Delta D_-^q$ has the form
in Eq.~\eqref{eq:cpm-quark-antiquark}, with the antiquark
distribution and the argument $-x_v$ throughout the
integrand and the lower limit.

The support is determined by the same kinematic restrictions
as in the unpolarized case~\cite{Aslan:2026mih} and is independent
of the choice of $\Gamma$. The two contributions vanish outside
the respective intervals
\begin{eqnarray}
-\frac{1-v}{2v}&\leq&x_v\leq\frac{1+v}{2v},\qquad \text{for }\,\,\Delta D_+^q,\nonumber
\end{eqnarray}
\begin{eqnarray}
-\frac{1+v}{2v}&\leq&x_v\leq\frac{1-v}{2v},\qquad \text{for }\,\,\Delta D_-^q.
\label{eq:cpm-branch-support}
\end{eqnarray}
The full QPDF therefore has support within
\begin{eqnarray}
-\frac{1+v}{2v}&\leq&x_v\leq\frac{1+v}{2v}.
\label{eq:total-support}
\end{eqnarray}

The origin of this overlap is kinematic. After the boost,
a massless quark with rest-frame momentum $\boldsymbol{k}$
has $x_v=(k_z+v|\boldsymbol{k}|)/(Mv)$.
For a quark moving directly against the boost,
$k_z=-|\boldsymbol{k}|$ gives
$x_v=-(1-v)|\boldsymbol{k}|/(Mv)$.
The lower bound $-(1-v)/(2v)$ is reached at the kinematic
limit $|\boldsymbol{k}|=M/2$.
Thus $\Delta D_+^q$ extends into negative $x_v$ for $v<1$.
By the same argument, $\Delta D_-^q$ extends into positive
$x_v$, so both contributions enter in the region
$|x_v|\leq(1-v)/(2v)$. In particular, for positive $x_v$,
the full antiquark QPDF is
\begin{eqnarray}
\Delta D^{\bar q}(x_v,\Gamma,v)&=&\Delta D_+^{\bar q}(x_v,\Gamma,v)+\Delta D_+^q(-x_v,\Gamma,v).
\label{eq:cpm-antiquark-decomposition}
\end{eqnarray}
Above $x_v=(1-v)/(2v)$, the quark contribution vanishes and
the antiquark QPDF is determined by the antiquark input alone.
The same overlap occurs in the unpolarized case
\cite{Aslan:2026mih}. What changes for helicity distributions is that both
polarized inputs can have either sign, so the quark contribution
in the antiquark region can either reinforce or oppose the
antiquark contribution, depending on the inputs and on the
factors multiplying $\Delta\mathcal{G}$ for the chosen $\Gamma$.
We return to the consequences of this in
Sec.~\ref{sec:sea-asymmetry}.

As $v\to1$, the overlap region shrinks to zero.
For fixed $0<x<1$, the contribution with argument $-x$
vanishes once $x>(1-v)/(2v)$, while the lower limit $L_+(x,v)$
approaches $Mx/2$. Both
Eqs.~\eqref{eq:one-D-gamma0gamma5}
and~\eqref{eq:one-D-gamma3gamma5} then reduce to
Eq.~\eqref{eq:one-D-PDF}, with $q$ replaced by $a$.
The full quark and antiquark QPDFs therefore approach
their respective helicity PDFs.

\section{Small-$\boldsymbol {x_v}$ behavior of helicity QPDF\lowercase{s} in the CPM}
\label{sec:small-x}

In CPM, the small-$x_v$ behavior of helicity QPDFs is determined by the
small-$x$ behavior of the input helicity PDFs. The model allows us to study this connection analytically in a region that is difficult to access in lattice QCD. We use the
expressions in Sec.~\ref{sec:cpm-qpdfs} to derive this connection
analytically for both choices of $\Gamma$.
At a fixed scale, consider
\begin{eqnarray}
g_1^a(x)&=&A x^{-B}+\ldots,\qquad x\to0^+,\qquad a=q,\bar q,
\label{eq:helicity-small-x-input}
\end{eqnarray}
where $B>0$, while $A$ can have either sign.
The dots denote subleading terms. The flavor and scale
dependence of $A$ and $B$ is suppressed below.
The covariant distribution corresponding to
Eq.~\eqref{eq:helicity-small-x-input} behaves as
\begin{eqnarray}
\Delta\mathcal{G}^a(P\cdot k)&=&\frac{A(B+1)(B+2)}{\pi M^3B}\left(\frac{2P\cdot k}{M^2}\right)^{-B-2}+\ldots,
\label{eq:covariant-helicity-small-x}
\end{eqnarray}
as $P\cdot k\to0^+$.

The expansion is taken for $x_v\to0^+$ at fixed $0<v<1$.
Both lower integration limits are small compared with $M/2$
in the region
\begin{eqnarray}
0<x_v&\ll&\frac{1-v}{2v}.
\label{eq:helicity-small-x-region}
\end{eqnarray}
For the contributions $\Delta D_+^a$, we obtain the same small-$x$
power as in the input helicity PDFs. The coefficients depend on
the nucleon velocity, the exponent $B$, and the choice of $\Gamma$,
\begin{eqnarray}
\Delta D_+^a(\pm x_v,\Gamma,v)&=&A C_\pm(\Gamma,v)x_v^{-B}+\ldots,\qquad x_v\to0^+.
\label{eq:helicity-small-x-branches}
\end{eqnarray}
The subscripts in $C_\pm$ refer to the positive and negative sides
of $x_v=0$. Both expressions describe the contribution
$\Delta D_+^a$ defined in Eq.~\eqref{eq:cpm-quark-antiquark}.
The coefficients are
\begin{eqnarray}
C_\pm(\gamma^3\gamma_5,v)&=&\left(\frac{1\pm v}{2v}\right)^B\left[\frac{1\pm v}{2}+\frac{1-v^2}{2B}\right],
\label{eq:helicity-small-x-coefficient3}
\end{eqnarray}
\begin{eqnarray}
C_\pm(\gamma^0\gamma_5,v)&=&\left(\frac{1\pm v}{2v}\right)^B\left[\frac{v\pm1}{2}\pm\frac{1-v^2}{B}-\frac{v(1-v^2)}{B^2}\right].
\label{eq:helicity-small-x-coefficient0}
\end{eqnarray}
For $0<v<1$ and $B>0$, the coefficient
$C_-(\gamma^0\gamma_5,v)$ is negative, while
$C_-(\gamma^3\gamma_5,v)$ is positive.
In this limit, the contribution evaluated at negative $x_v$
therefore has the opposite sign to its input helicity PDF for
$\Gamma=\gamma^0\gamma_5$ and the same sign for
$\Gamma=\gamma^3\gamma_5$.
The sign of the full QPDF still depends on both input
distributions.

For a common exponent $B_q=B_{\bar q}=B$, we include
the antiquark contribution through
Eq.~\eqref{eq:cpm-quark-antiquark} to obtain the full QPDF
on the two sides of zero.
\begin{eqnarray}
\Delta D^q(x_v,\Gamma,v)&=&\left[A_q C_+(\Gamma,v)+A_{\bar q}C_-(\Gamma,v)\right]x_v^{-B}+\ldots,\nonumber
\end{eqnarray}
\begin{eqnarray}
\Delta D^q(-x_v,\Gamma,v)&=&\left[A_q C_-(\Gamma,v)+A_{\bar q}C_+(\Gamma,v)\right]x_v^{-B}+\ldots,
\label{eq:helicity-small-x-full}
\end{eqnarray}
for $x_v\to0^+$. Thus, both the quark and antiquark inputs
contribute to the leading behavior on either side of zero
for $v<1$. If the quark and antiquark exponents differ,
each contribution retains its own power, and its coefficient
is evaluated with the corresponding exponent.
The more singular term determines the leading behavior
unless its coefficient vanishes.

For both choices of $\Gamma$, the coefficients satisfy
\begin{eqnarray}
\lim_{v\to1}C_+(\Gamma,v)&=&1,\qquad \lim_{v\to1}C_-(\Gamma,v)=0.
\label{eq:helicity-small-x-coefficient-limits}
\end{eqnarray}
These limits reproduce the quark and antiquark PDF coefficients
on the positive and negative sides, respectively. They do not
establish uniform convergence near $x_v=0$, because the region
of validity in Eq.~\eqref{eq:helicity-small-x-region}
shrinks as $v\to1$. At any fixed $x_v>0$, the asymptotic
formula no longer applies once $(1-v)/(2v)$ falls below $x_v$.

For $0<B<1$, the $|x_v|^{-B}$ singularity is integrable
at zero. The first-moment sum rules can therefore hold
even when the QPDF diverges at $x_v=0$.

\subsection{Sum Rules in CPM}
\label{sec:cpm-sum-rules}

In this section, we evaluate the sum rules of
Sec.~\ref{sec:sum-rules} explicitly in the CPM. The relation
between the first moments of the helicity QPDFs and the flavor
axial charge provides a check of the model expressions.

In the massless limit of the CPM, $A_6^q=A_7^q=0$.
Thus, $I_6^q$ in Eq.~\eqref{eq:integrated-trace} vanishes, and only
$A_8^q$ contributes to the axial-vector trace. The first moments
can therefore be expressed directly in terms of
$\Delta\mathcal{G}^q$. We denote the term in $A_8^q$ proportional
to $\Theta_{\mathrm{kin}}^{(+)}$ and its contribution to the
coefficient $C_8^q$ in Eq.~\eqref{eq:a8-tensor} by $A_{8,+}^q$
and $C_{8,+}^q$, respectively. In the nucleon rest frame,
the spatial components of Eq.~\eqref{eq:a8-tensor} give a tensor
proportional to $-\delta^{ij}C_{8,+}^q$. Rotational symmetry
replaces $k^ik^j$ by $\delta^{ij}\boldsymbol{k}^{\,2}/3$
under the integral. Carrying out the energy integration
using $\delta(k^2)$ then gives
\begin{eqnarray}
C_{8,+}^q&=&-\frac13\int\mathrm{d}^4k\,\boldsymbol{k}^{\,2}A_{8,+}^q=-\frac{M^2}{6}\int\mathrm{d}^3k\,\Theta(M-2k)\,\Delta\mathcal{G}^q(Mk),
\label{eq:cpm-c8-density}
\end{eqnarray}
where $k=|\boldsymbol{k}|$. Consequently, the first moment
of the quark helicity PDF is
\begin{eqnarray}
\int_0^1\mathrm{d}x\,g_1^q(x)&=&-\frac{2C_{8,+}^q}{M^2}=\frac{4\pi}{3}\int_0^{M/2}\mathrm{d}k\,k^2\Delta\mathcal{G}^q(Mk).
\label{eq:cpm-radial-moment}
\end{eqnarray}

The contribution of $A_{8,+}^q$ to the axial-vector trace,
denoted by $T_{\mathrm{CPM},+}^\mu(k)$, has the integral
\begin{eqnarray}
\int\mathrm{d}^4k\,T_{\mathrm{CPM},+}^\mu(k)&=&-\frac{4C_{8,+}^q}{M}S^\mu=2MS^\mu\int_0^1\mathrm{d}x\,g_1^q(x).
\label{eq:cpm-integrated-trace}
\end{eqnarray}
The common normalization and the relations
$MS^0=\lambda P_z$ and $MS^3=\lambda P^0$ imply
\begin{eqnarray}
\int_{-\infty}^{\infty}\mathrm{d}x_v\,\Delta D_+^q(x_v,\gamma^0\gamma_5,v)&=&v\int_{-\infty}^{\infty}\mathrm{d}x_v\,\Delta D_+^q(x_v,\gamma^3\gamma_5,v)=\int_0^1\mathrm{d}x\,g_1^q(x).
\label{eq:cpm-combined-sum-rule}
\end{eqnarray}
These integrals cover the full support of $\Delta D_+^q$,
including its negative-$x_v$ part for $v<1$.
The same relations hold for antiquarks, with
$\Delta\mathcal{G}^q$ replaced by
$\Delta\mathcal{G}^{\bar q}$ and $g_1^q$ by $g_1^{\bar q}$.

Including the antiquark contribution through
Eq.~\eqref{eq:cpm-quark-antiquark} gives the full flavor
axial charge,
$g_A^q=\int_0^1\mathrm{d}x\,[g_1^q(x)+g_1^{\bar q}(x)]$.
The full CPM QPDFs therefore satisfy
\begin{eqnarray}
\int_{-\infty}^{\infty}\mathrm{d}x_v\,\Delta D^q(x_v,\gamma^0\gamma_5,v)&=&v\int_{-\infty}^{\infty}\mathrm{d}x_v\,\Delta D^q(x_v,\gamma^3\gamma_5,v)=g_A^q.
\label{eq:cpm-full-sum-rules}
\end{eqnarray}
This reproduces the general sum rules in
Eq.~\eqref{eq:helicity-sum-rules}.

\section{Numerical Results for QPDF\lowercase{s}}

For the numerical results, we use the helicity PDFs $g_1^q(x)$
from the BDSSV24-NLO LHAPDF
parameterization~\cite{Borsa:2024mss} at
$\mu^2=4\text{GeV}^2$ for $a=u,\bar{u},d,\bar{d},s$.
The parameterization assumes $g_1^s(x)=g_1^{\bar{s}}(x)$.
We determine the polarized covariant function
$\Delta\mathcal{G}^q(P\cdot k)$ from Eq.~\eqref{eq:PDF-to-H}
and the QPDFs from Eqs.~\eqref{eq:one-D-gamma0gamma5}
and~\eqref{eq:one-D-gamma3gamma5}. To study the approach to the
PDF limit, we show the distributions for $v=0.5,0.7,0.9$, corresponding to
$P_z\simeq0.54,0.92,1.94\,\mathrm{GeV}$, respectively.

The flavor dependence is fixed by the input helicity PDFs.
We compare the two axial projections and examine how the
quark contribution in the antiquark region changes the
polarized sea asymmetry for $v<1$.

\subsection{CPM Results for $\boldsymbol{x_v\Delta D^q(x_v,\Gamma,v)}$}
\label{sec:numerical-results}

\begin{figure}[H]
    \centering
    \begin{minipage}[b]{0.24\linewidth}
        \includegraphics[width=\linewidth]{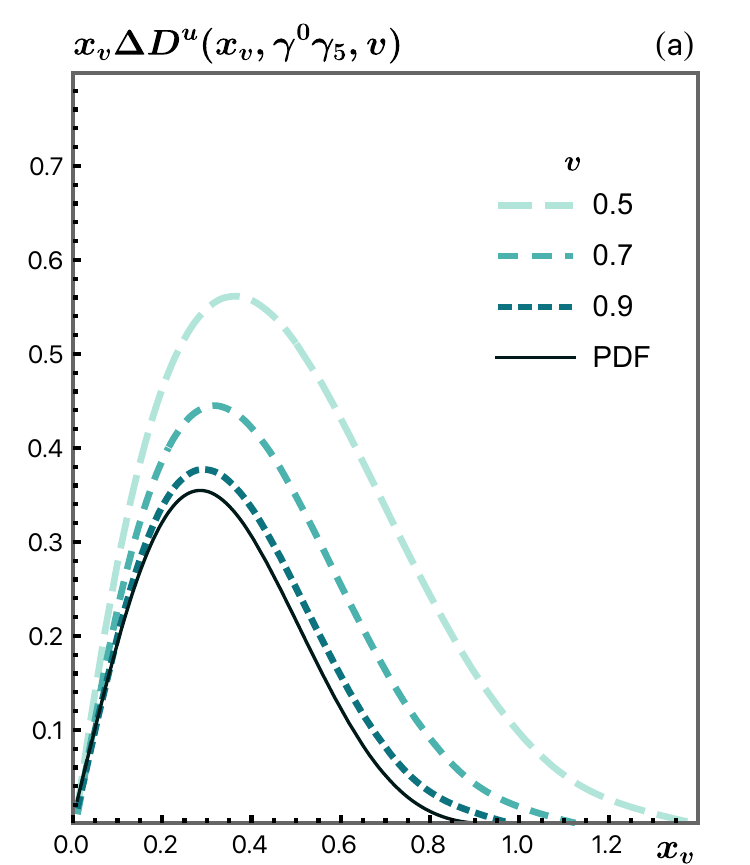}
    \end{minipage}
    \begin{minipage}[b]{0.24\linewidth}
        \includegraphics[width=\linewidth]{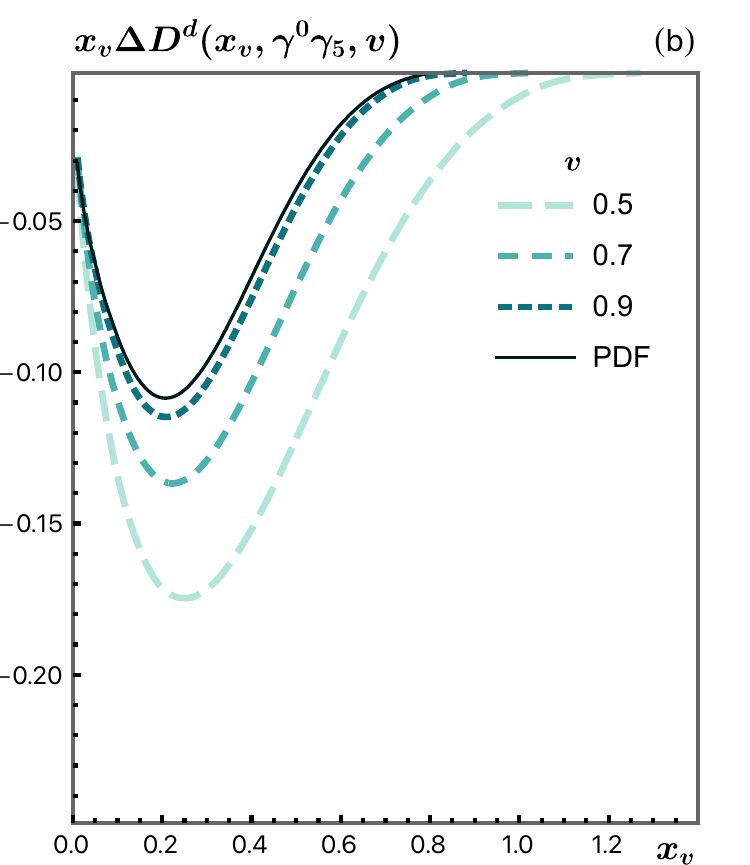}
    \end{minipage}
    \begin{minipage}[b]{0.24\linewidth}
        FIG. 1: The QPDF distributions $x_v\Delta D^q(x_v,\gamma^0\gamma_5,v)$
        in the CPM at $\mu^2=4\text{GeV}^2$ for the flavors
        $u,d,\bar{u},\bar{d},s$. The QPDFs are shown as dashed
        lines for velocities $v=0.5,0.7,0.9$, with the dark solid
        line representing $xg_1^q(x)$ at $x=x_v$.
        \vspace{5mm}
    \end{minipage}
    \vspace{2mm}
    \par
    \begin{minipage}[t]{0.24\linewidth}
        \includegraphics[width=\linewidth]{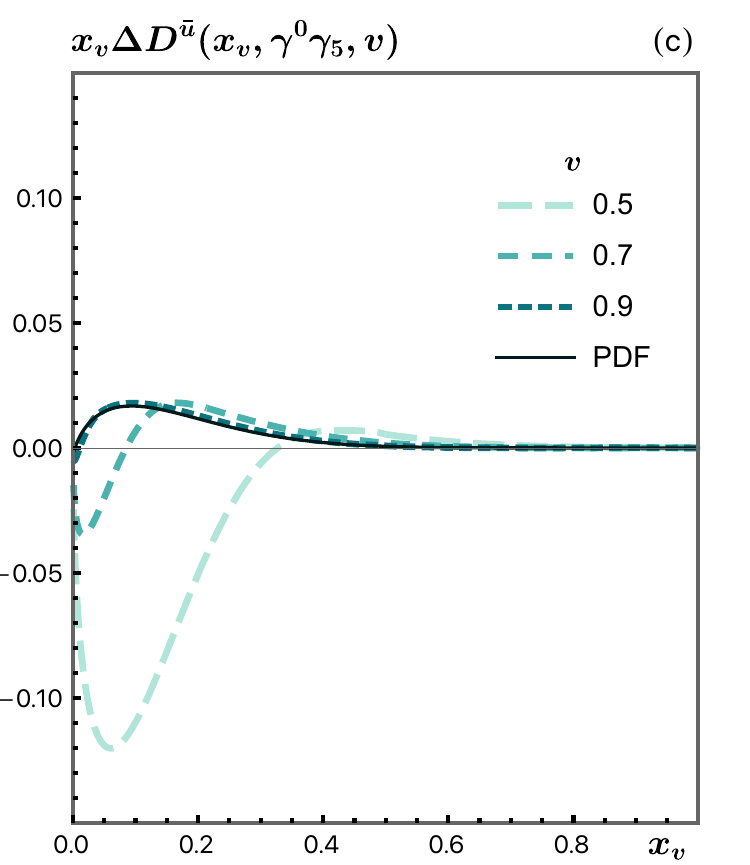}
    \end{minipage}
    \begin{minipage}[t]{0.24\linewidth}
        \includegraphics[width=\linewidth]{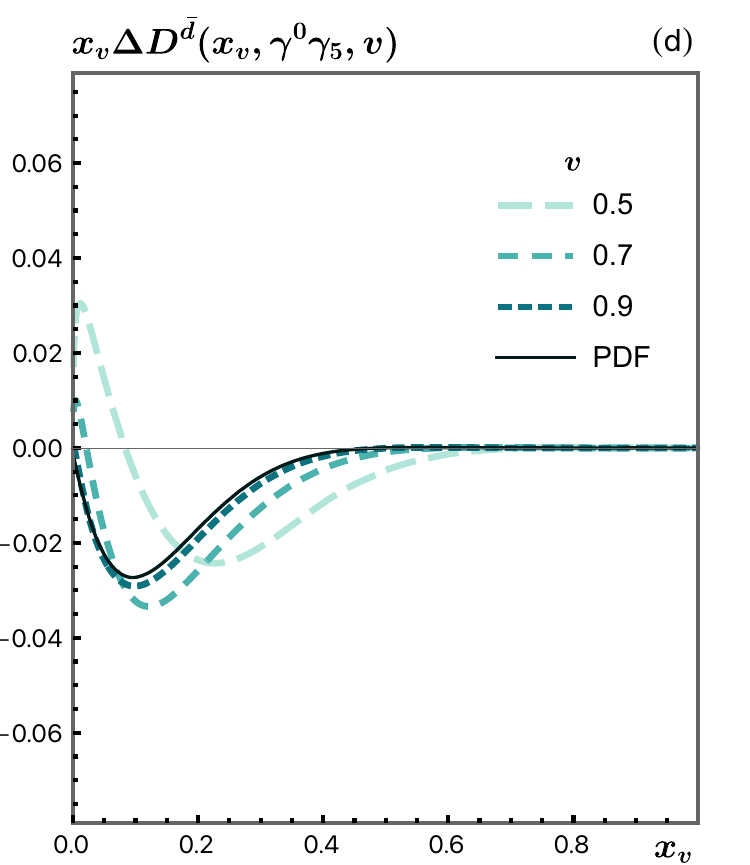}
    \end{minipage}
    \begin{minipage}[t]{0.24\linewidth}
        \includegraphics[width=\linewidth]{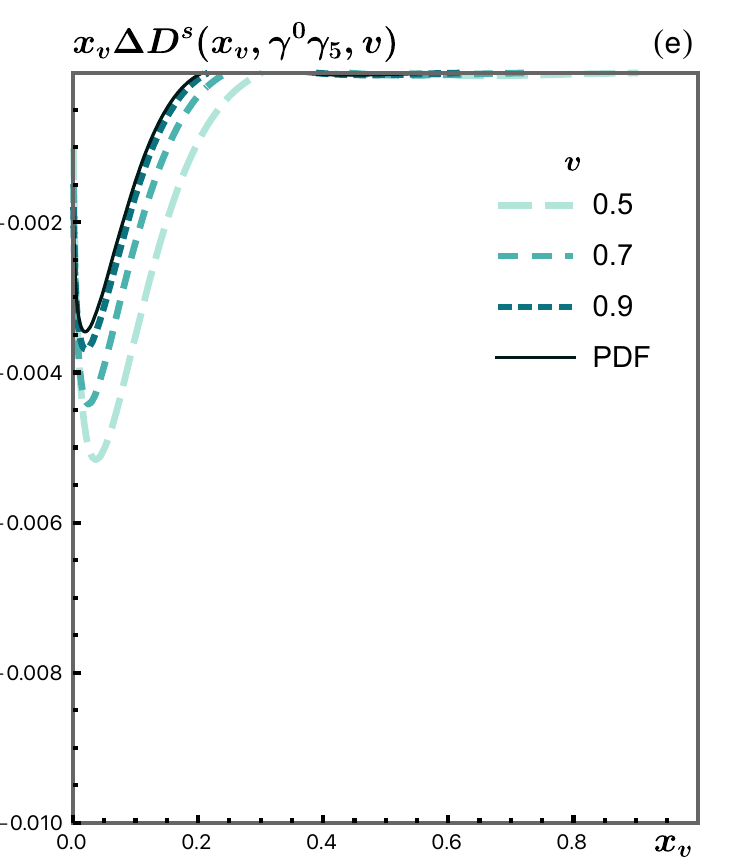}
    \end{minipage}
    \captionlistentry{}
    \label{fig:gamma0gamma5-QPDFs}
\end{figure}

In Fig.~\ref{fig:gamma0gamma5-QPDFs}, we show the CPM results for
$x_v\Delta D^q(x_v,\gamma^0\gamma_5,v)$ at the chosen velocities.
The curves are plotted for $x_v\geq10^{-2}$.
The reference curves show $xg_1^q(x)$, evaluated at $x=x_v$
for comparison.

The $u,d,s$ quark distributions show a similar pattern of
convergence. For the $u$- and $d$-quarks, the effects of $v<1$
modify both the magnitude and position of the peak. Among the
velocities shown, deviations from the light-cone PDFs are largest
at $v=0.5$ and decrease as $v$ increases. The QPDFs extend beyond
$x_v=1$, where the PDFs vanish.

The $\bar{u}$ and $\bar{d}$ QPDFs differ in shape from the PDFs
at $v=0.5,0.7$. For positive $x_v$, the quark contribution
to the antiquark QPDF is restricted to $x_v\leq(1-v)/(2v)$,
as discussed in Sec.~\ref{sec:cpm-qpdfs}.
For $v=0.5,0.7,0.9$, the upper boundary is approximately
$0.50$, $0.21$, and $0.056$, respectively.
The region affected by the quark contribution therefore
becomes smaller as $v$ increases.

The $d$- and $s$-quark QPDFs are negative, like the corresponding
PDFs. For antiquarks, the QPDF and PDF can have opposite signs.
The distribution $\Delta D^{\bar{u}}(x_v,\gamma^0\gamma_5,v)$
develops a negative contribution at small $x_v$ for $v=0.5,0.7$,
although the $\bar u$ PDF is positive there. At $v=0.5$, it
changes sign at small $x_v$ before becoming negative.
This behavior follows from the overlap discussed in
Sec.~\ref{sec:cpm-qpdfs}. For $v<1$, the sign of the full
antiquark QPDF depends on the quark contribution in the
antiquark region as well as on the antiquark input.

\begin{figure}[H]
    \centering
    \begin{minipage}[t]{0.24\linewidth}
        \includegraphics[width=\linewidth]{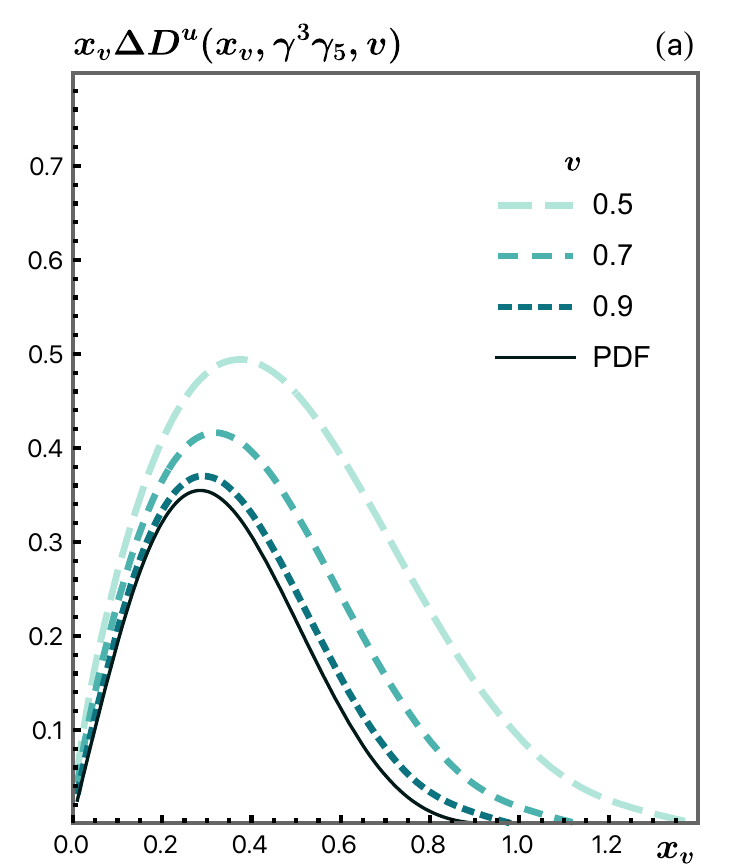}
    \end{minipage}
    \begin{minipage}[t]{0.24\linewidth}
        \includegraphics[width=\linewidth]{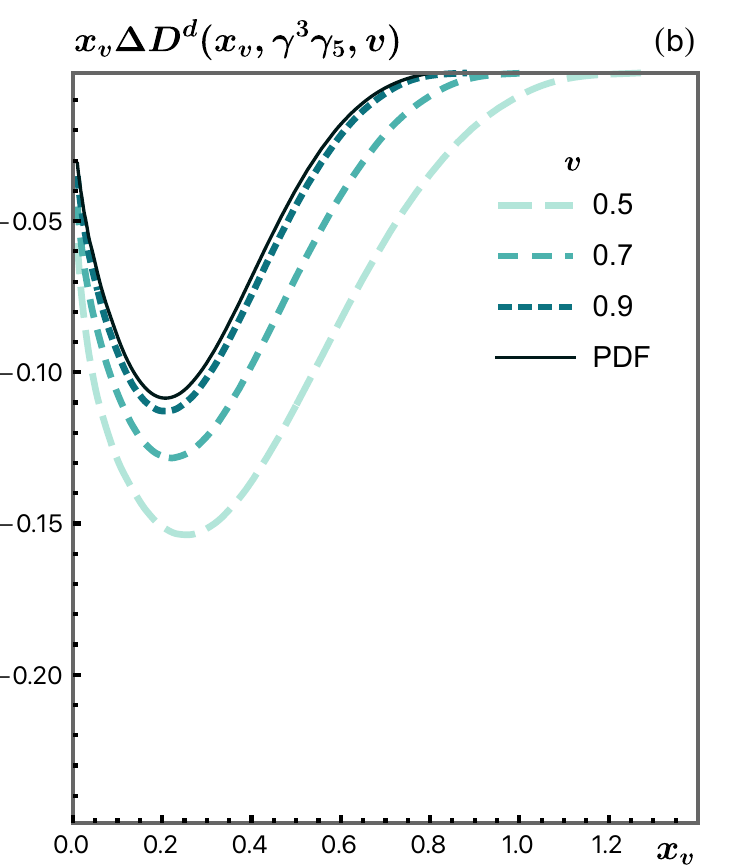}
    \end{minipage}
    \begin{minipage}[b]{0.24\linewidth}
        FIG. 2. The QPDF distributions $x_v\Delta D^q(x_v,\gamma^3\gamma_5,v)$
        in the CPM at $\mu^2=4\text{GeV}^2$ for the flavors
        $u,d,\bar{u},\bar{d},s$. The QPDFs are shown as dashed
        lines for velocities $v=0.5,0.7,0.9$, with the dark solid
        line representing $xg_1^q(x)$ at $x=x_v$.
        \vspace{5mm}
    \end{minipage}
    \vspace{2mm}
    \par
    \begin{minipage}[t]{0.24\linewidth}
        \includegraphics[width=\linewidth]{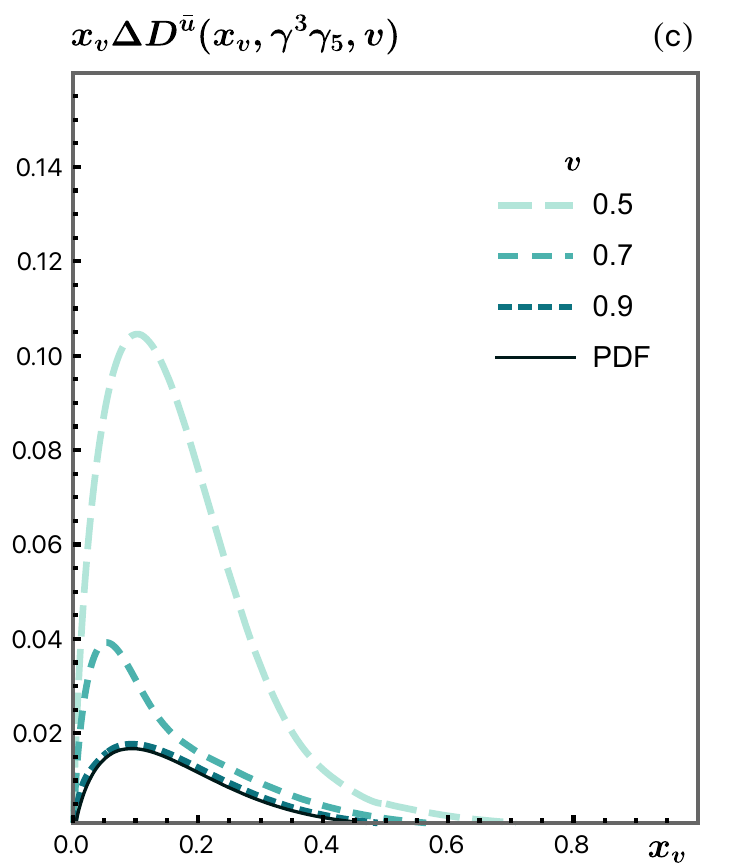}
    \end{minipage}
    \begin{minipage}[t]{0.24\linewidth}
        \includegraphics[width=\linewidth]{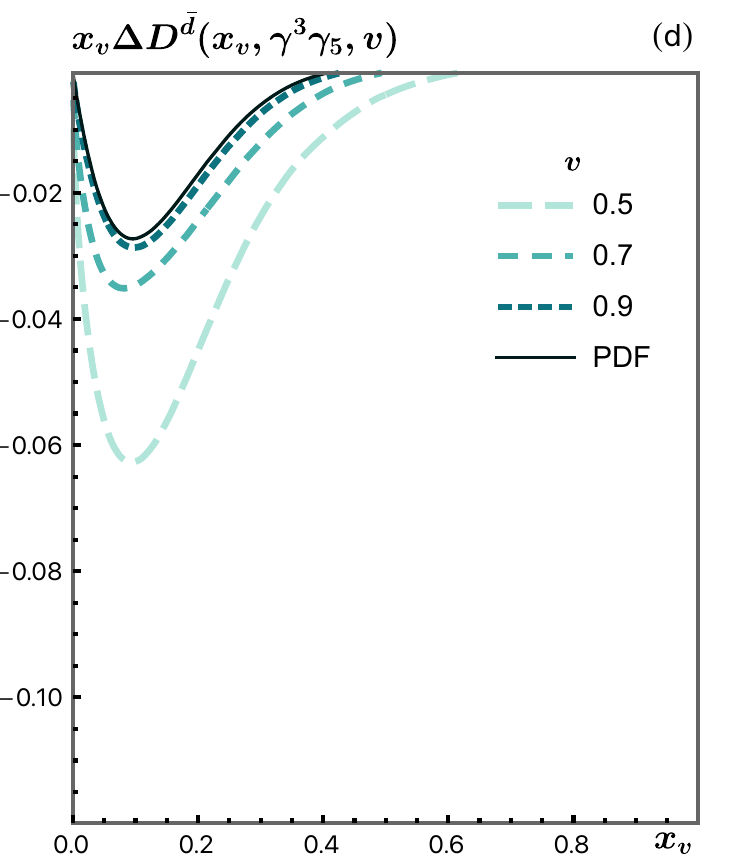}
    \end{minipage}
    \begin{minipage}[t]{0.24\linewidth}
        \includegraphics[width=\linewidth]{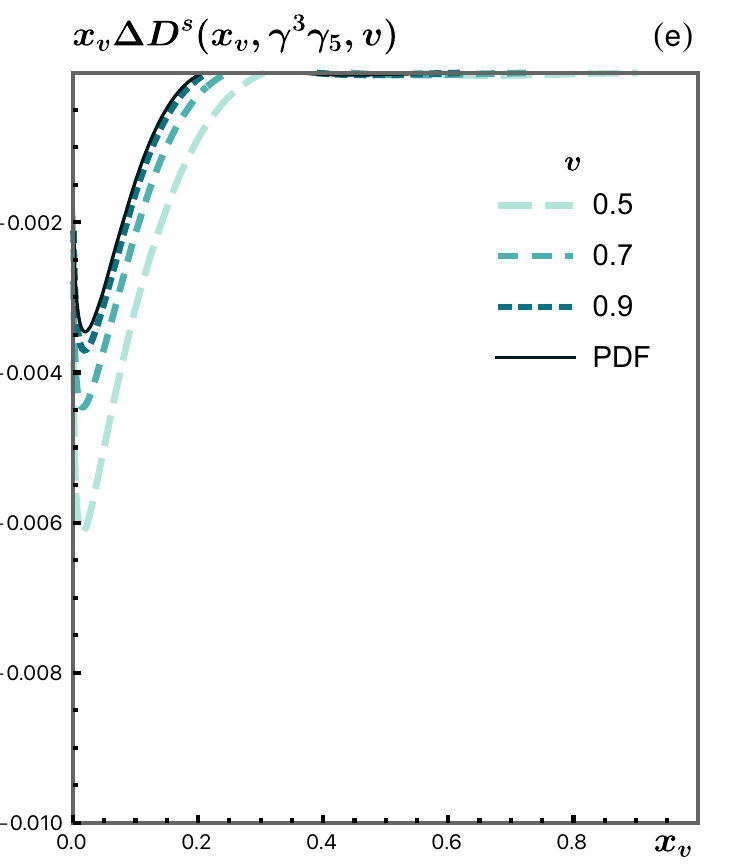}
    \end{minipage}
    \captionlistentry{}
    \label{fig:gamma3gamma5-QPDFs}
\end{figure}

In Fig.~\ref{fig:gamma3gamma5-QPDFs}, we show the CPM results for
$x_v\Delta D^q(x_v,\gamma^3\gamma_5,v)$.
We use the same scales for the $u,d,s$ quarks and different
scales for $\bar{u},\bar{d}$ to display the differences in shape.
The velocities $v=0.5,0.7,0.9$ are the same as in the
$\gamma^0\gamma_5$ case.

The QPDFs for the $u,d,s$ quarks are similar for both choices
of $\Gamma$, while those for the $\bar{u}$ and $\bar{d}$ quarks differ in shape and magnitude. The distribution $\Delta D^{\bar{u}}(x_v,\gamma^3\gamma_5,v)$ remains
positive over the plotted region and is enhanced at $v=0.5$.
The negative contribution observed for $\Gamma=\gamma^0\gamma_5$ is absent. The distribution $\Delta D^{\bar{d}}(x_v,\gamma^3\gamma_5,v)$ remains
negative over the plotted region, with a deeper minimum at
smaller $v$. Both distributions approach the corresponding PDFs as $v\to1$.

At large $x_v$, both choices of $\Gamma$ show systematic deviations
from the light-cone PDFs, as in previous model studies
\cite{Son:2019ghf, Aslan:2026mih} and in line with the
momentum dependence seen in lattice calculations
\cite{Alexandrou:2017huk, Alexandrou:2019lfo}.
We compare the two choices directly in
Sec.~\ref{sec:comparison-gamma}.

\subsection{Comparison of $\boldsymbol{\gamma^0\gamma_5}$ and $\boldsymbol{\gamma^3\gamma_5}$}
\label{sec:comparison-gamma}

\begin{figure}[H]
    \centering
    \begin{minipage}[t]{0.25\linewidth}
        \includegraphics[width=\linewidth]{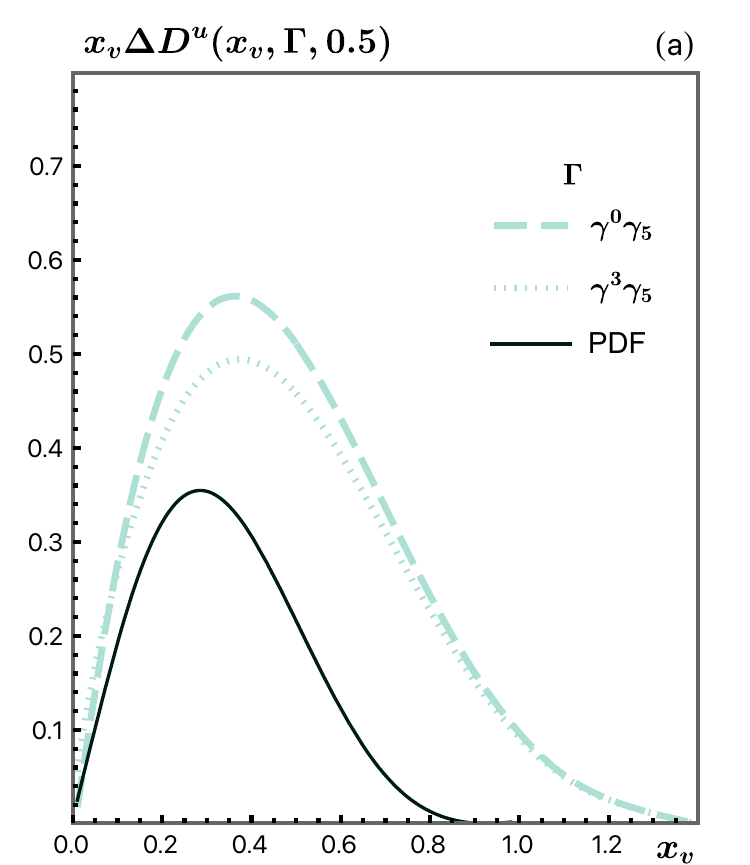}
    \end{minipage}
    \begin{minipage}[t]{0.25\linewidth}
        \includegraphics[width=\linewidth]{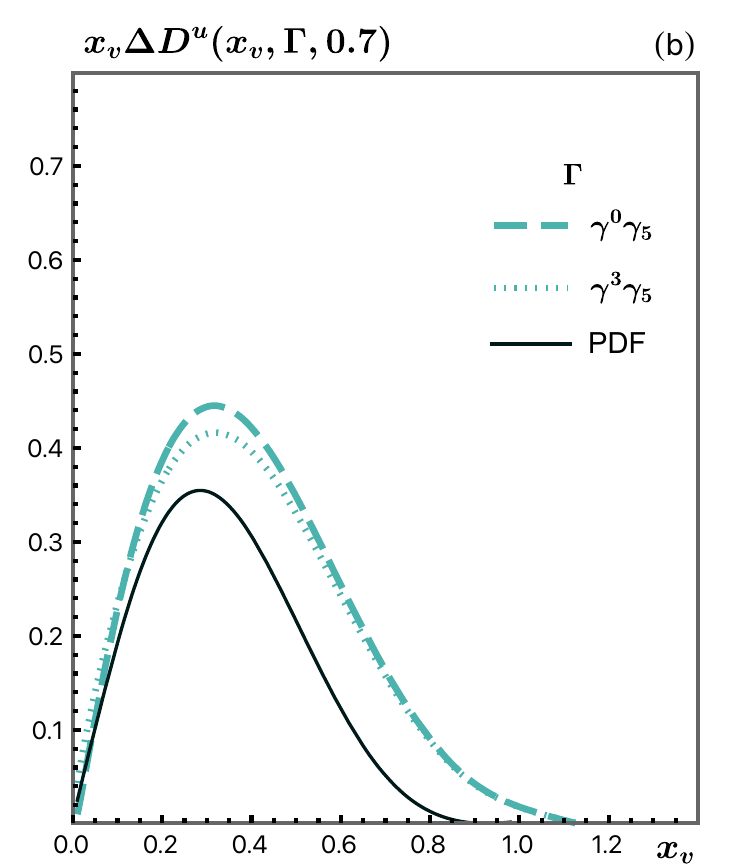}
    \end{minipage}
    \begin{minipage}[t]{0.25\linewidth}
        \includegraphics[width=\linewidth]{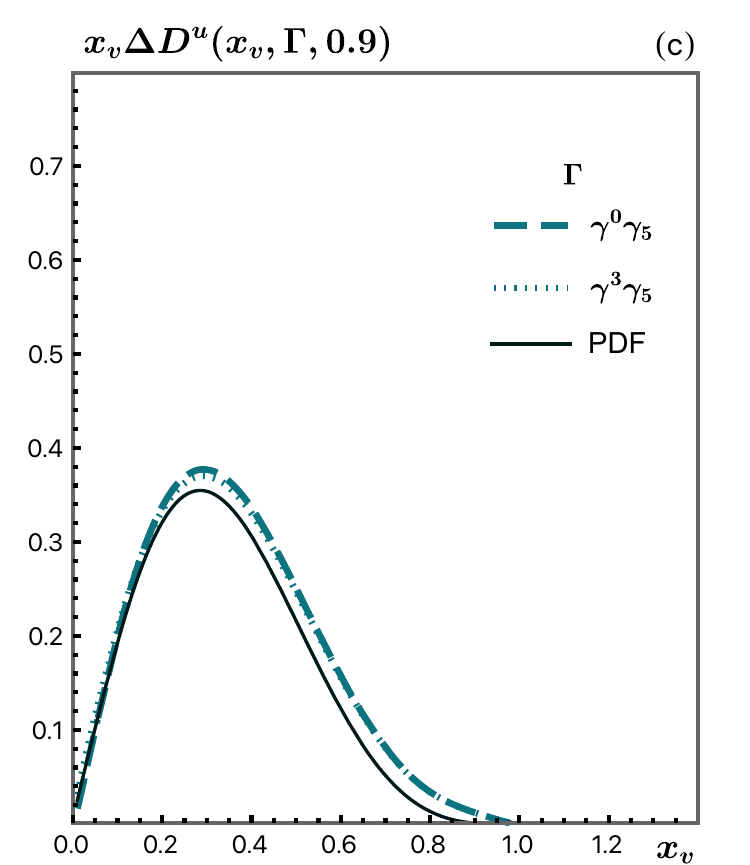}
    \end{minipage}
    \vspace{2mm}
    \par
    \begin{minipage}[t]{0.25\linewidth}
        \includegraphics[width=\linewidth]{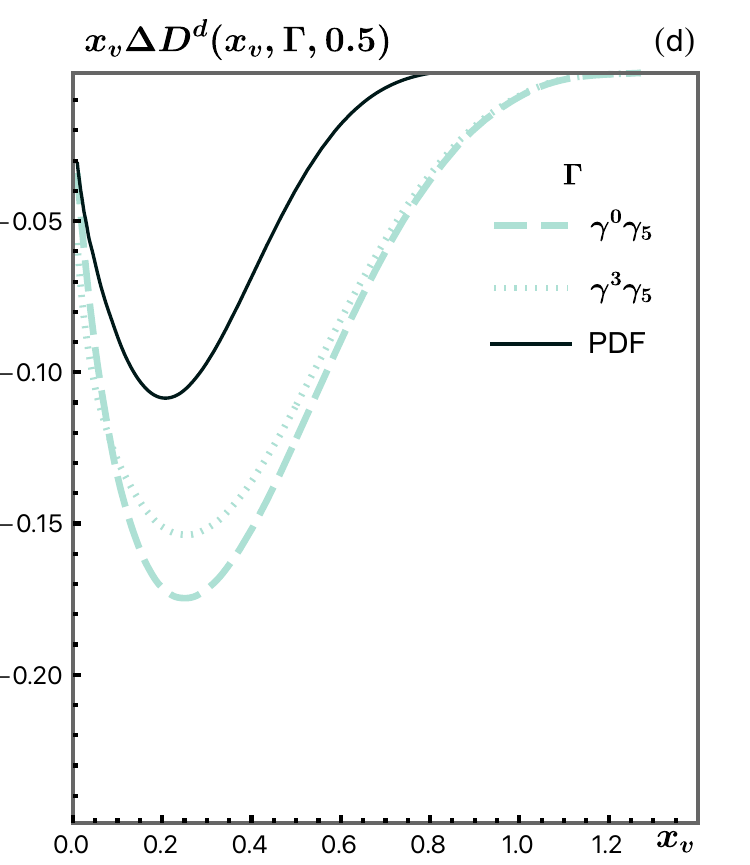}
    \end{minipage}
    \begin{minipage}[t]{0.25\linewidth}
        \includegraphics[width=\linewidth]{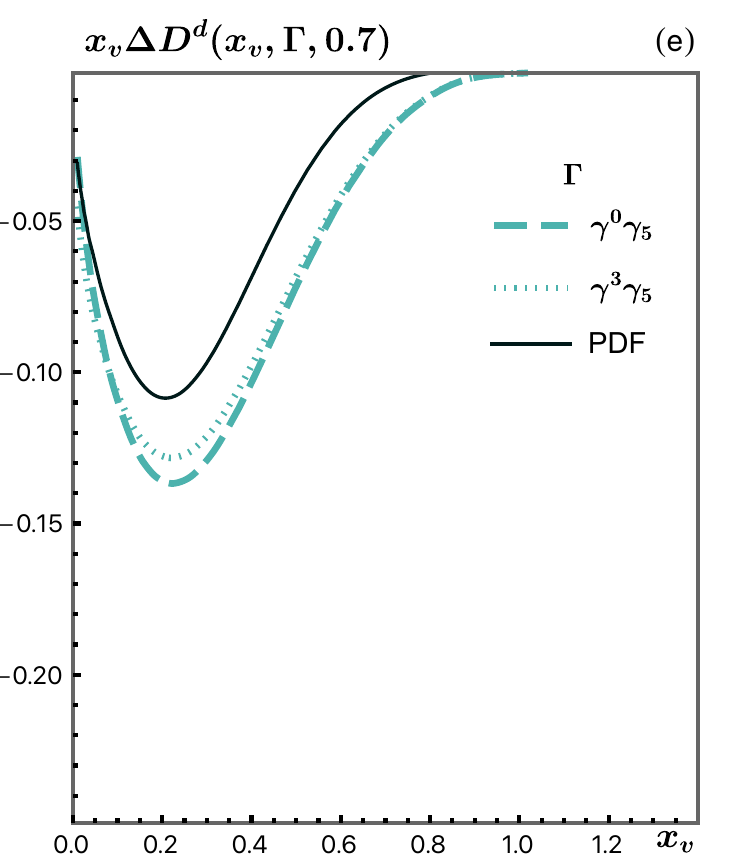}
    \end{minipage}
    \begin{minipage}[t]{0.25\linewidth}
        \includegraphics[width=\linewidth]{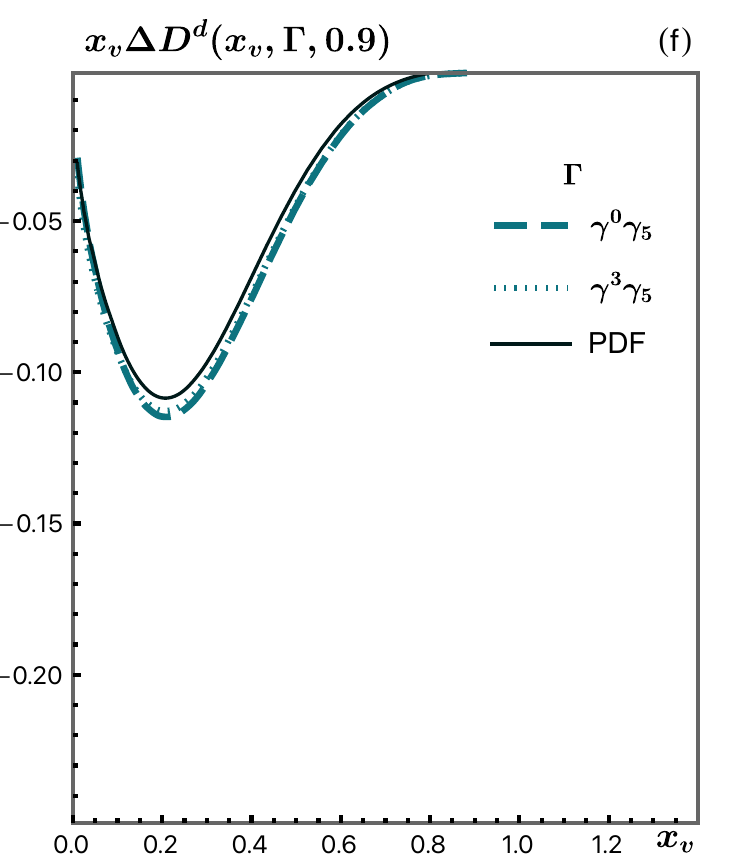}
    \end{minipage}
    \caption{The QPDFs $x_v\Delta D^q(x_v,\Gamma,v)$ for
    $q=u,d$ and $\Gamma=\gamma^0\gamma_5,\gamma^3\gamma_5$
    in the CPM at $\mu^2=4\text{GeV}^2$ and $v=0.5,0.7,0.9$.
    The reference curves show $xg_1^q(x)$ at $x=x_v$.}
    \label{fig:QPDF-comparison}
\end{figure}

Figure~\ref{fig:QPDF-comparison} compares the two choices of
Dirac matrix $\Gamma$ for the $u$- and $d$-quarks at
$v=0.5,0.7,0.9$. The reference curves show $xg_1^q(x)$,
evaluated at $x=x_v$ for comparison.
The two QPDFs nearly coincide in both the
small-$x_v$ and large-$x_v$ regions, although both differ
systematically from the PDFs at large $x_v$.
With the common normalization used here, the choice
$\gamma^3\gamma_5$ gives closer agreement with the PDF than
$\gamma^0\gamma_5$ in the intermediate-$x_v$ region for the
velocities shown.

\begin{figure}[H]
    \centering
    \begin{minipage}[t]{0.27\linewidth}
        \includegraphics[width=\linewidth]{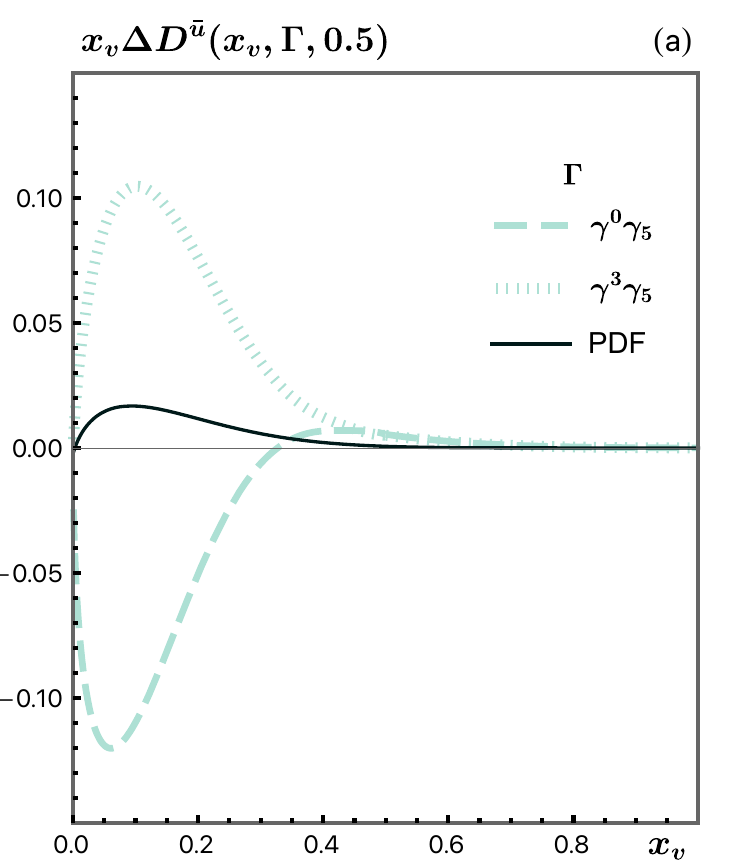}
    \end{minipage}
    \begin{minipage}[t]{0.27\linewidth}
        \includegraphics[width=\linewidth]{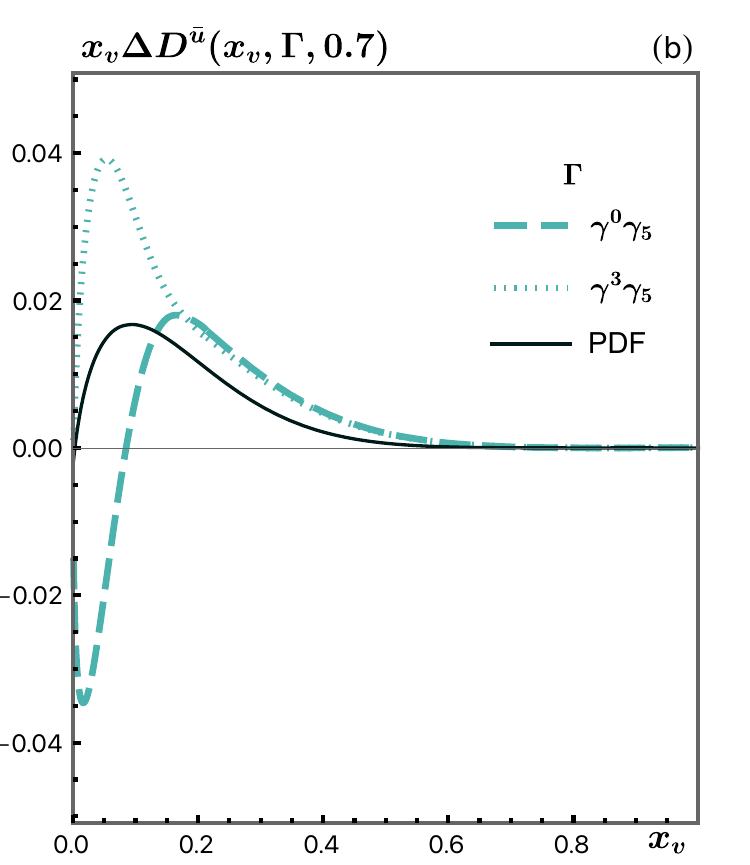}
    \end{minipage}
    \begin{minipage}[t]{0.27\linewidth}
        \includegraphics[width=\linewidth]{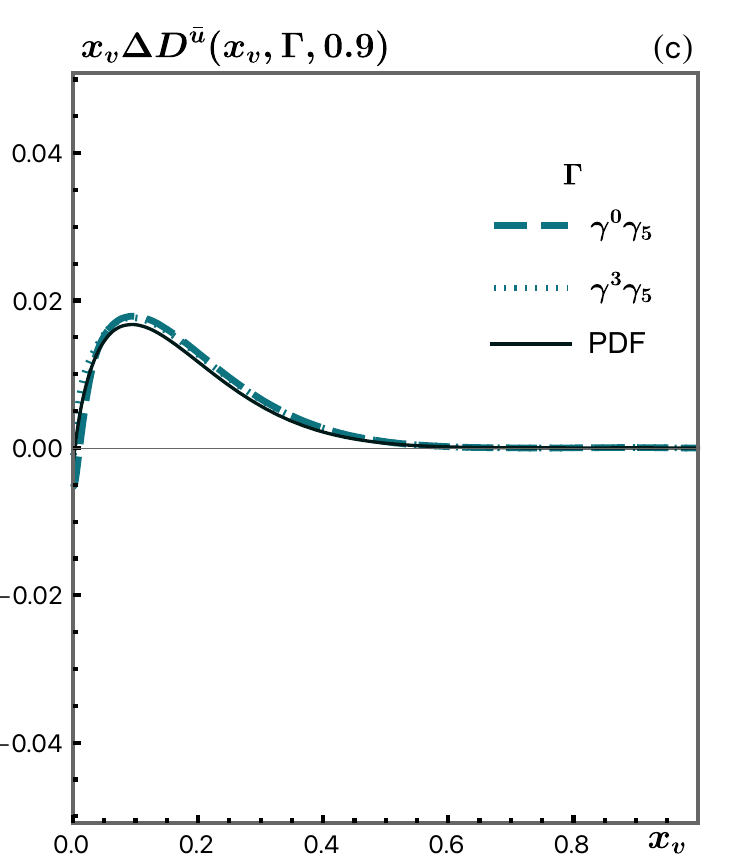}
    \end{minipage}
    \vspace{2mm}
    \par
    \begin{minipage}[t]{0.27\linewidth}
        \includegraphics[width=\linewidth]{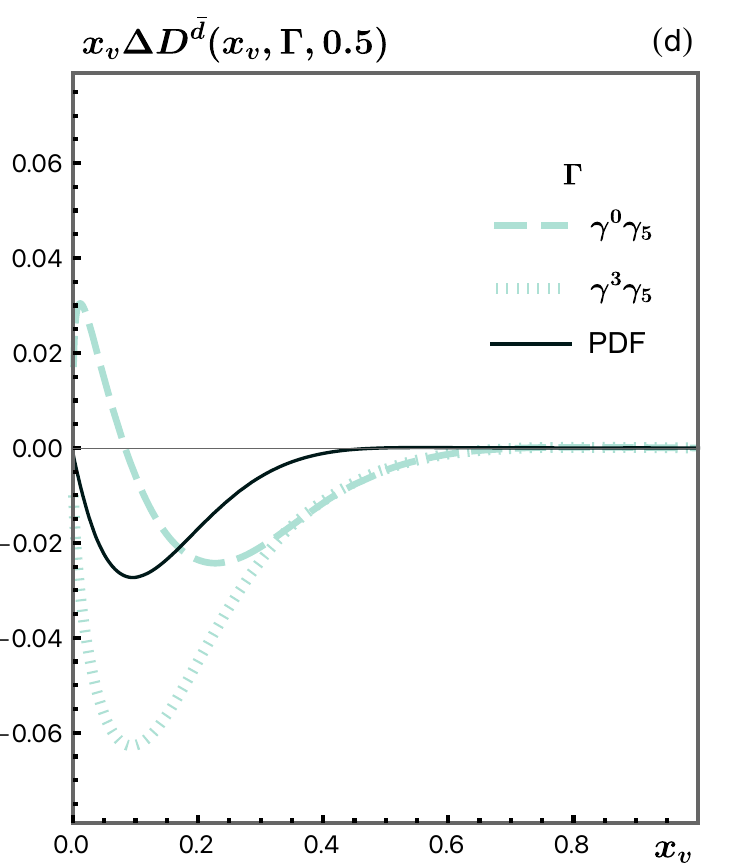}
    \end{minipage}
    \begin{minipage}[t]{0.27\linewidth}
        \includegraphics[width=\linewidth]{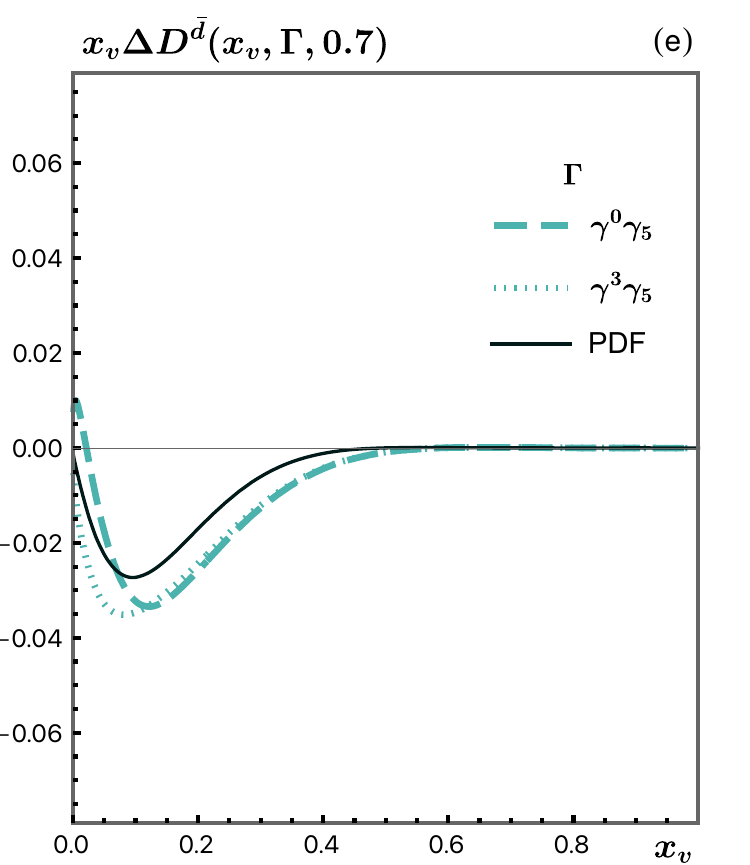}
    \end{minipage}
    \begin{minipage}[t]{0.27\linewidth}
        \includegraphics[width=\linewidth]{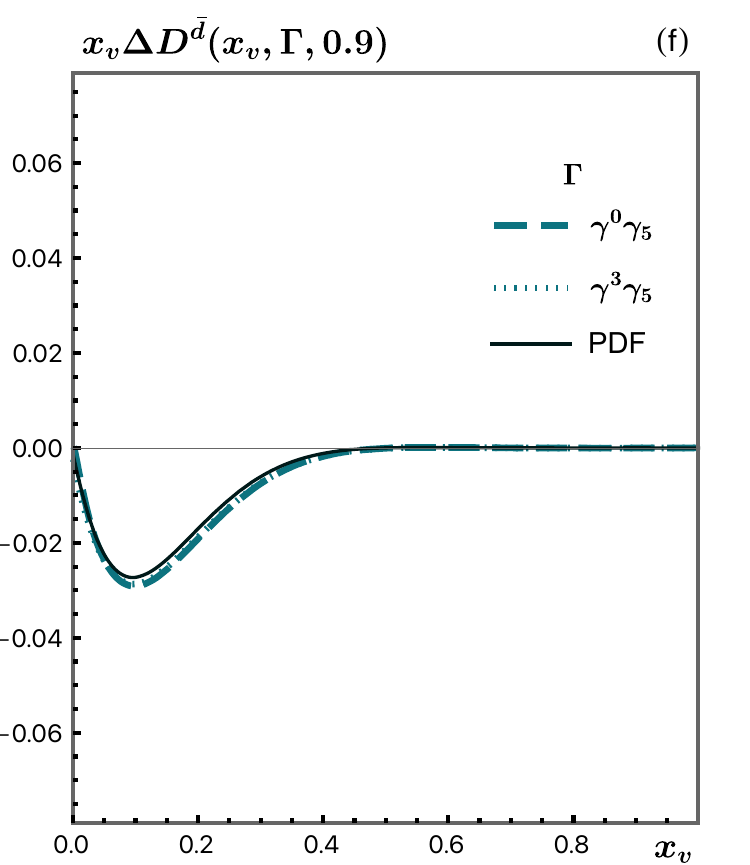}
    \end{minipage}
    \caption{The QPDFs $x_v\Delta D^{\bar q}(x_v,\Gamma,v)$
    for $\bar q=\bar u,\bar d$ and
    $\Gamma=\gamma^0\gamma_5,\gamma^3\gamma_5$ in the CPM
    at $\mu^2=4\text{GeV}^2$ and $v=0.5,0.7,0.9$.
    The reference curves show $xg_1^{\bar q}(x)$ at $x=x_v$.}
    \label{fig:Anti-QPDF-Comparison}
\end{figure}

For the antiquark distributions, the comparison depends on
the choice of $\Gamma$ and on the quark contribution in the
antiquark region, as shown in
Fig.~\ref{fig:Anti-QPDF-Comparison}.
Outside the overlap region defined in
Sec.~\ref{sec:cpm-qpdfs}, both QPDFs are determined by the same
covariant function $\Delta\mathcal{G}^{\bar q}(P\cdot k)$.
The two expressions still differ through the factors
multiplying this function in
Eqs.~\eqref{eq:one-D-gamma0gamma5}
and~\eqref{eq:one-D-gamma3gamma5}.
For $\bar u$, the $\gamma^0\gamma_5$ distribution becomes
negative in part of the small-$x_v$ region at $v=0.5,0.7$,
while the $\gamma^3\gamma_5$ distribution remains positive.

With the common normalization used here, $\gamma^3\gamma_5$
is closer to the quark PDF at intermediate $x_v$.
For the antiquarks and for the sea asymmetry discussed in
Sec.~\ref{sec:sea-asymmetry}, neither choice is closer over
the whole plotted region. The comparison also depends on
normalization. Multiplying the spatial QPDF by $v$, as in
Ref.~\cite{Bhattacharya:2021boh}, gives it the axial-charge
first moment of Sec.~\ref{sec:sum-rules} and reduces its
magnitude at every $x_v$, which can change which choice lies
closer to the PDF.

The factor $1-v^2$ in
Eq.~\eqref{eq:helicity-quasi-difference} multiplies an integral
that also depends on $v$ through the delta function.
The explicit factor alone therefore does not determine the
size or sign of the difference for $v<1$.
The sum rules constrain integrals over the full support,
including $x_v<0$ and $x_v>1$, where differences in one region
can be compensated elsewhere. Our conclusions about closer
agreement refer to the model, normalization, and momentum
fractions shown.

\subsection{Comparison to Lattice QCD Results}
\label{sec:lattice}

\begin{figure}[H]
    \centering
    \begin{minipage}[t]{0.42\linewidth}
        \includegraphics[width=\linewidth]{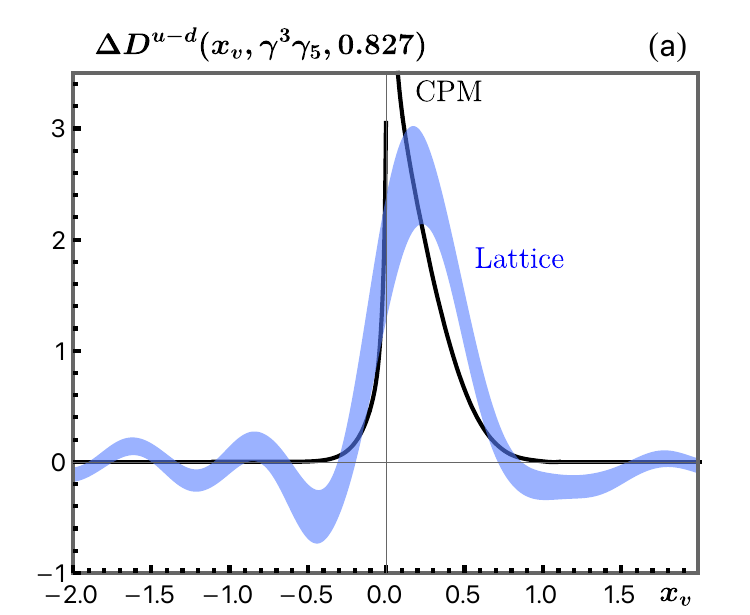}
    \end{minipage}
    \begin{minipage}[t]{0.42\linewidth}
        \includegraphics[width=\linewidth]{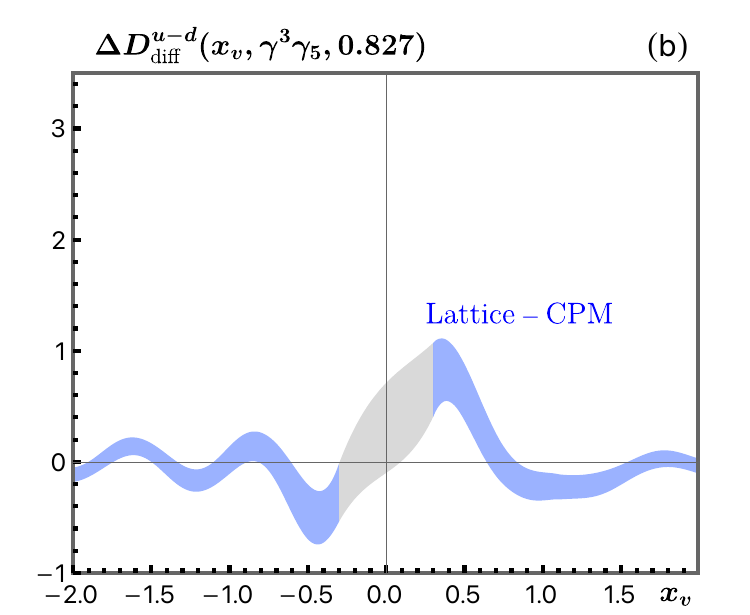}
    \end{minipage}
    \caption{(a) Isovector helicity QPDF $(\Delta D^u-\Delta D^d)(x_v,\gamma^3\gamma_5,v)$ at $\mu^2=4\text{GeV}^2$ from lattice QCD compared with the CPM result. The nucleon momentum is $P_z=1.38\:\text{GeV}$, corresponding to $v=0.827$. (b) Difference between the lattice and model QPDFs. In the lightly shaded region $|x_v|<0.3$, the difference is replaced by a cubic polynomial fit to guide the eye.}
    \label{fig:Lattice}
\end{figure}

In Fig.~\ref{fig:Lattice}, we compare the lattice QCD
results \cite{Alexandrou:2019lfo} with the CPM results for the
isovector helicity QPDF
$(\Delta D^u-\Delta D^d)(x_v,\gamma^3\gamma_5,v)$.
We use the largest nucleon momentum available in
Ref.~\cite{Alexandrou:2019lfo}, $P_z=1.38\:\text{GeV}$,
corresponding to $v=0.827$. The calculation uses a
$48^3\times96$ lattice with spacing $a=0.094\:\text{fm}$,
spatial extent $L=4.5\:\text{fm}$, and pion mass
$130\:\text{MeV}$. The band represents the uncertainty in the
lattice results.

The lattice result has a broader maximum than the CPM result,
which rises sharply near $x_v=0$. The difference between the
lattice and model results shows oscillatory behavior outside
the lightly shaded region.

As in our unpolarized study \cite{Aslan:2026mih}, we mark
$|x_v|<0.3$ as an approximate region where effects from
truncating the Fourier transform may be important.
The limitations of the Fourier reconstruction near zero are
discussed in Ref.~\cite{Alexandrou:2019lfo}.
We replace the difference in this region with a cubic
polynomial fit to guide the eye.

In the CPM, partons are on-shell, whereas lattice QCD imposes no
such condition. The comparison may therefore provide information
about effects absent from the model. However, the difference also
contains lattice uncertainties and cannot be attributed entirely
to off-shell effects.

\subsection{Flavor Asymmetry of the Polarized Sea}
\label{sec:sea-asymmetry}

We now study the flavor asymmetry of the polarized sea.
For $v<1$, the QPDF asymmetry can have the opposite sign
to the input PDF asymmetry. By separating the quark and
antiquark contributions in the CPM, we can identify the
origin of this sign reversal.

The flavor asymmetry of the polarized sea is described by
\begin{eqnarray}
g_1^{\bar u}(x)-g_1^{\bar d}(x)&=&\Delta\bar u(x)-\Delta\bar d(x).
\label{eq:pdf-asym}
\end{eqnarray}
It measures the difference between the spin polarizations
of $\bar u$ and $\bar d$ in the nucleon.
A nonzero asymmetry was predicted in the chiral quark-soliton
model \cite{Diakonov:1996sr} and subsequently studied in
Refs.~\cite{Dressler:1999zg,Goeke:2000ym}.
In the large-$N_c$ expansion, the difference
$g_1^{\bar u}(x)-g_1^{\bar d}(x)$ appears at leading order
\cite{Dressler:1999zg}.
The flavor dependence of antiquark helicity PDFs has
also been studied in global analyses
\cite{deFlorian:2009vb,Nocera:2014gqa}.

Measurements of longitudinal single-spin asymmetries in
$W^\pm$ production at RHIC provide constraints on the
individual antiquark helicity distributions.
The STAR results \cite{STAR:2018fty} provide evidence for
$g_1^{\bar u}>g_1^{\bar d}$ in $0.05<x<0.25$.
These data were included in the JAM global analysis
\cite{Cocuzza:2022jye}.
In the present work, the BDSSV24 input PDFs
\cite{Borsa:2024mss} also contain this asymmetry.
Both NLO and NNLO results show positive $g_1^{\bar u}(x)$
and negative $g_1^{\bar d}(x)$ at moderately large $x$
at $Q^2=10\,\mathrm{GeV}^2$, making the asymmetry positive
and nonzero in this region.
The present calculation is performed at
$\mu^2=4\,\mathrm{GeV}^2$.

\begin{figure}[H]
    \centering
    \begin{minipage}[t]{0.27\linewidth}
        \includegraphics[width=\linewidth]{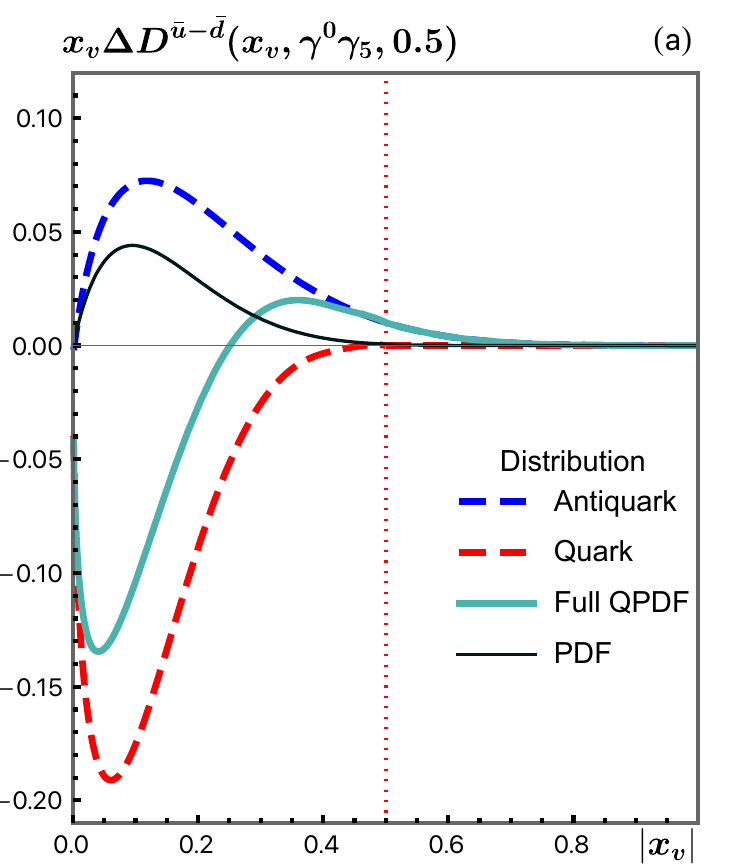}
    \end{minipage}
    \hspace{3mm}
    \begin{minipage}[t]{0.27\linewidth}
        \includegraphics[width=\linewidth]{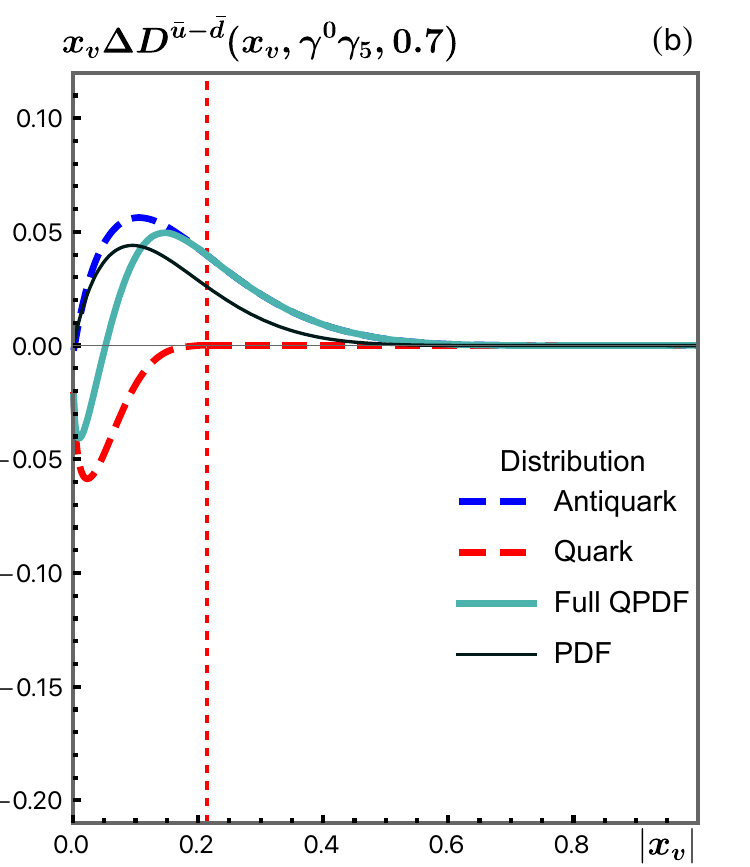}
    \end{minipage}
    \hspace{3mm}
    \begin{minipage}[t]{0.27\linewidth}
        \includegraphics[width=\linewidth]{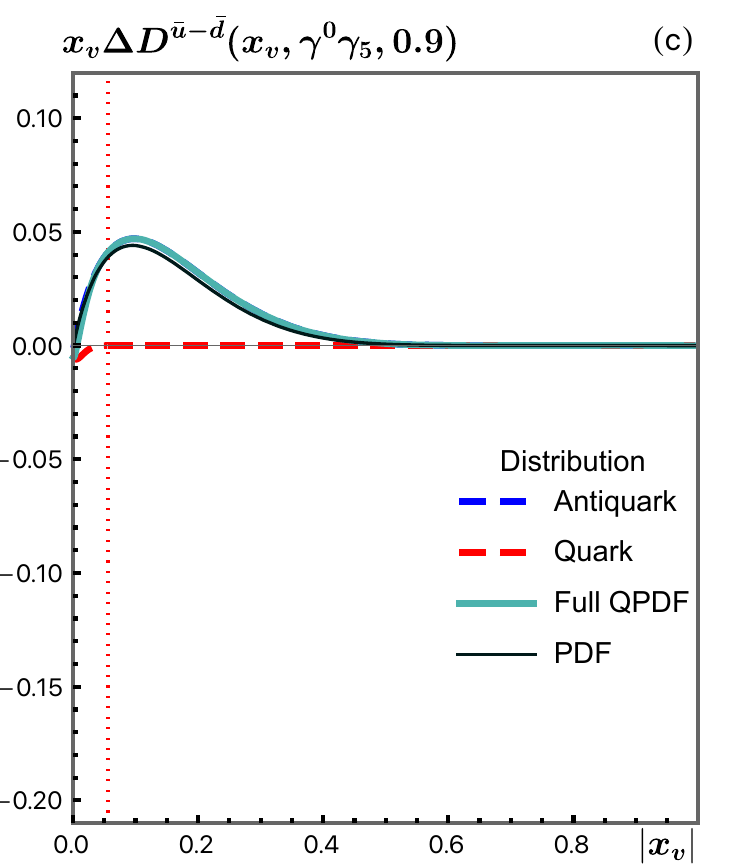}
    \end{minipage}

    \vspace{3mm}

    \begin{minipage}[t]{0.27\linewidth}
        \includegraphics[width=\linewidth]{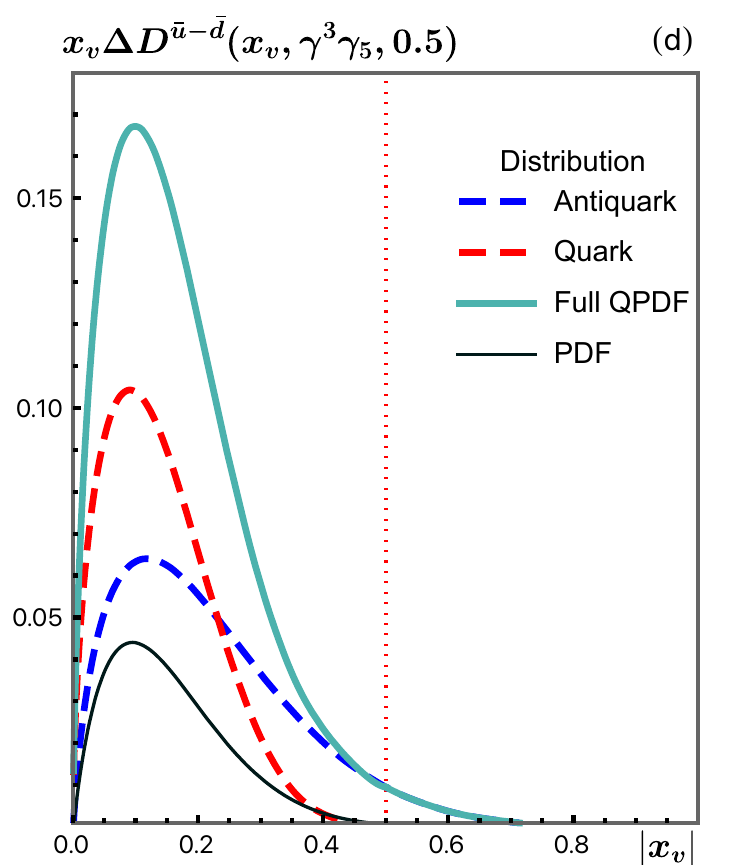}
    \end{minipage}
    \hspace{3mm}
    \begin{minipage}[t]{0.27\linewidth}
        \includegraphics[width=\linewidth]{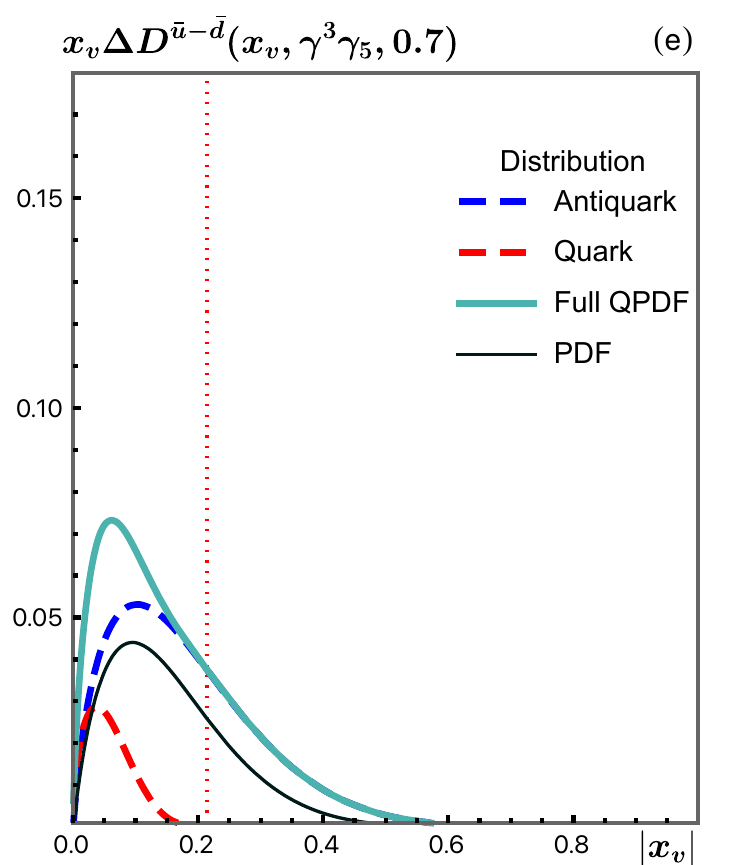}
    \end{minipage}
    \hspace{3mm}
    \begin{minipage}[t]{0.27\linewidth}
        \includegraphics[width=\linewidth]{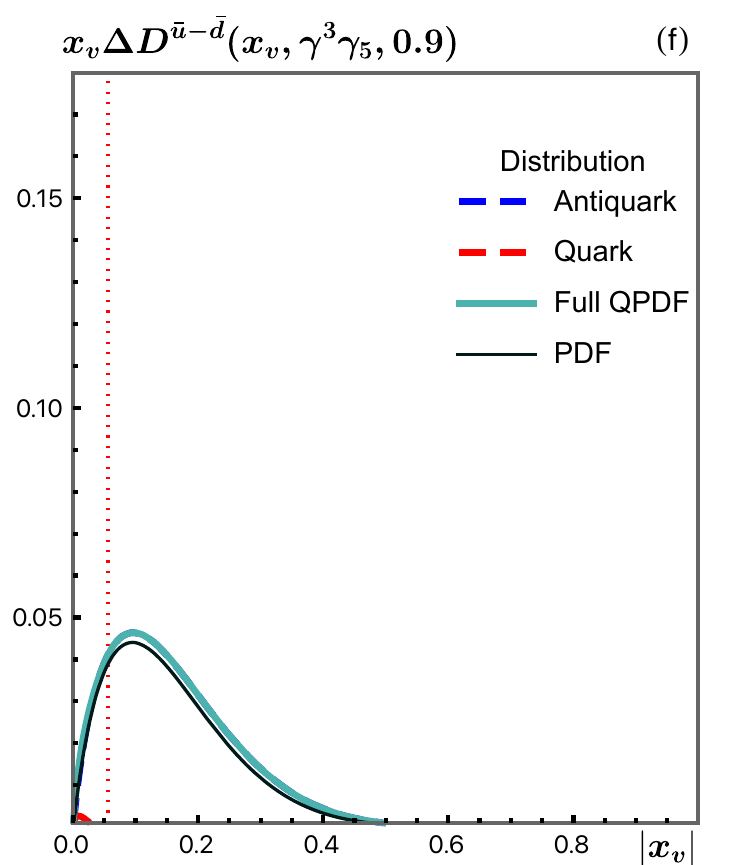}
    \end{minipage}
    \caption{The polarized sea-quark flavor asymmetry
    $x_v[\Delta D^{\bar u}(x_v,\Gamma,v)-\Delta D^{\bar d}(x_v,\Gamma,v)]$ at $\mu^2=4\,\mathrm{GeV}^2$. The upper row shows $\Gamma=\gamma^0\gamma_5$ and the lower row $\Gamma=\gamma^3\gamma_5$, with $v=0.5,0.7,0.9$ from left to right. The antiquark QPDFs are shown for $x_v>0$,
    with $x=x_v$ for the PDF comparison. The blue curves show the antiquark contribution, the red curves the quark contribution in the antiquark region, and the teal curves the full QPDF asymmetry, as given by  Eq.~\eqref{eq:sea-asymmetry-decomposition}. The black curves show the input PDF asymmetry $x[g_1^{\bar u}(x)-g_1^{\bar d}(x)]$. The vertical dotted lines mark $x_v=(1-v)/(2v)$, the upper boundary of the quark contribution in the antiquark region. To the right of these lines, this contribution vanishes and the full QPDF asymmetry coincides with the antiquark contribution.}
    \label{fig:sea-asymmetry}
\end{figure}

Fig.~\ref{fig:sea-asymmetry} shows
$x_v[\Delta D^{\bar u}(x_v,\Gamma,v)-\Delta D^{\bar d}(x_v,\Gamma,v)]$
for both choices of $\Gamma$ at $v=0.5,0.7,0.9$.
The reference curves show $x[g_1^{\bar u}(x)-g_1^{\bar d}(x)]$,
evaluated at $x=x_v$ for comparison.
For positive $x_v$, the antiquark QPDFs satisfy
$\Delta D^{\bar q}(x_v,\Gamma,v)=\Delta D^q(-x_v,\Gamma,v)$.
The sea-quark QPDF asymmetry can then be written as
\begin{eqnarray}
\Delta D^{\bar u}(x_v,\Gamma,v)-\Delta D^{\bar d}(x_v,\Gamma,v)&=&\Delta D_+^{\bar u}(x_v,\Gamma,v)-\Delta D_+^{\bar d}(x_v,\Gamma,v)+\Delta D_+^u(-x_v,\Gamma,v)-\Delta D_+^d(-x_v,\Gamma,v).
\label{eq:sea-asymmetry-decomposition}
\end{eqnarray}
The relative importance of these contributions depends
on the sizes of the quark and antiquark flavor differences.
If the antiquark difference is small, even a modest quark
contribution can substantially change the QPDF asymmetry.
The sea asymmetry can therefore remain sensitive to the
nucleon boost even when the individual distributions
appear close to their PDF limits. The first two terms are determined by the difference
$\Delta\mathcal{G}^{\bar u}(P\cdot k)-\Delta\mathcal{G}^{\bar d}(P\cdot k)$,
while the remaining terms depend on
$\Delta\mathcal{G}^{u}(P\cdot k)-\Delta\mathcal{G}^{d}(P\cdot k)$.
Within the overlap region, the QPDF asymmetry thus contains
both antiquark and quark flavor differences, even though the
PDF asymmetry involves only antiquarks.
Above $x_v=(1-v)/(2v)$, only the antiquark contribution remains.

The factors multiplying the polarized covariant functions in
Eqs.~\eqref{eq:one-D-gamma0gamma5}
and~\eqref{eq:one-D-gamma3gamma5} determine how the quark and
antiquark contributions combine for each axial projection.
For the input used, the quark contribution to the asymmetry
in the antiquark region is negative for $\gamma^0\gamma_5$
and positive for $\gamma^3\gamma_5$.
At $v=0.5,0.7$, the negative quark contribution for
$\gamma^0\gamma_5$ exceeds the positive antiquark
contribution in magnitude in part of the small-$x_v$
region, reversing the sign of the full asymmetry.
At $v=0.7$, the negative region is narrower and the
negative asymmetry is smaller in magnitude than at
$v=0.5$.
For $\gamma^3\gamma_5$, the two contributions add, so the
asymmetry keeps the positive sign of the PDF asymmetry but is
enhanced in magnitude. The same cancellation that reverses the sign for
$\gamma^0\gamma_5$ at small $x_v$ also brings it closer to the
PDF in part of the intermediate-$x_v$ region, which is why
neither choice is uniformly better here.

The quark contribution extends to $x_v=0.50$, $0.21$,
and $0.056$ for $v=0.5,0.7,0.9$, respectively.
The intermediate velocity shows how the region affected
by this contribution contracts as the boost increases.
At $v=0.9$, both projections are close to the PDF on
the scale of the figure. For a fixed positive $x_v$, the support condition gives a lower bound on the boost needed to remove the quark contribution,
\begin{eqnarray}
    v&>&\frac{1}{1+2x_v},\qquad P_z>\frac{M}{2\sqrt{x_v(1+x_v)}}.
\end{eqnarray}
For example, the velocity must exceed approximately $0.909$ at $x_v=0.05$ and $0.980$ at $x_v=0.01$. The antiquark contribtion still depends on $v$ above this threshold. 
Multiplying the spatial QPDF by $v$ changes its
magnitude but leaves this comparison of signs unchanged.
At the largest nucleon momentum used in
Sec.~\ref{sec:lattice}, $v=0.827$, the overlap region extends
to $x_v\approx0.10$. In this region, the CPM asymmetry also
contains the quark flavor difference.

The small-$x_v$ analysis in Sec.~\ref{sec:small-x} gives an
explicit relation between the leading QPDF behavior and the
assumed small-$x$ helicity PDFs. This allows us to study the
input dependence of the polarized sea asymmetry analytically,
including the velocity dependence of its leading coefficients.

This complements lattice extractions, where the available
nucleon momenta and spatial separations limit the information
on small-$x$ PDFs. An early analysis combining polarized
inclusive DIS data with coordinate-space lattice matrix
elements did not favor a large
$g_1^{\bar u}-g_1^{\bar d}$ asymmetry and discussed these
limitations \cite{Bringewatt:2020ixn}.

\section{Conclusion}

We presented a study of helicity QPDFs in general quark models where there are no explicit gauge degrees of freedom. The models respect Lorentz symmetry and the amplitudes describing the quark correlator are finite, or regularized or renormalized in a way that preserves this symmetry. Within this framework, we derived the amplitude expressions for two Dirac structures $\Gamma=\gamma^0\gamma_5$ and $\Gamma=\gamma^3\gamma_5$. We showed that both approach the helicity PDF when $v\to 1$ at fixed nonzero $x_v$.

We derived the axial-charge sum rules for both choices of $\Gamma$ from the same local axial current. Keeping a common normalization makes the velocity
factors in their first moments explicit. The axial-current matrix element is proportional to $MS^\mu$, with $MS^0=\lambda P_z$ and
$MS^3=\lambda P^0$ for longitudinal polarization.
Normalization by $P_z$ therefore gives $g_A^q$ for
$\Gamma=\gamma^0\gamma_5$ and $g_A^q/v$ for
$\Gamma=\gamma^3\gamma_5$. The additional factor $v$ in the latter definition used by Ref.~\cite{Bhattacharya:2021boh}
compensates this velocity dependence.
In the unpolarized case, the vector-current matrix element
is proportional to $P^\mu$, placing the factor $1/v$
in the first moment for $\Gamma=\gamma^0$. We verified these sum rules explicitly in the CPM using
both the covariant amplitudes and the PDF and QPDF integrals. Their $u-d$ combination gives the isovector axial charge $g_A=g_A^u-g_A^d$ entering the Bjorken sum rule \cite{Bjorken:1966jh}.

For explicit calculations, we chose to work in the CPM, in which on-shell massless partons have covariant instrinsic motion and the helicity PDFs serve as input at a fixed scale. We derived the QPDF expressions and their support regions, and presented numerical results using the BDSSV24-NLO helicity PDFs. Using the same normalization for both choices of $\Gamma$, we compared their approach to the PDFs in different $x_v$ regions. For the velocities shown, $\Gamma=\gamma^3\gamma_5$ is in closer agreement with the $u$- and $d$-quark PDFs
at intermediate $x_v$. For antiquarks, neither choice is definitively closer to the PDF over the whole plotted region.

The different behavior of the two choices of $\Gamma$ is also seen in the polarized sea flavor asymmetry. In the CPM, this contribution is restricted to $0<x_v\leq(1-v)/(2v)$, where the QPDF asymmetry contains both quark and antiquark helicity flavor differences. For the model input used, their cancellation reverses the sign of the asymmetry for $\gamma^0\gamma_5$ in part of the small-$x_v$ region at $v=0.5,\,0.7$. For $\gamma^3\gamma_5$, the contributions add and enhance the positive asymmetry. At $v=0.7$, the negative asymmetry for $\gamma^0\gamma_5$ is smaller in magnitude and confined
to a narrower region than at $v=0.5$, while the enhancement for $\gamma^3\gamma_5$ is also reduced. Since the input sea asymmetry is held fixed, these changes describe how it appears in QPDFs at $v<1$.

The behavior of these quark and antiquark contributions
near $x_v=0$ can be studied analytically in the CPM. For inputs of the form $g_1^a(x)\sim A_a x^{-B_a}$, each contribution retains the power of its corresponding PDF, while its coefficient depends on the small-$x$
exponent, the velocity, and the choice of $\Gamma$. Both quark and antiquark inputs contribute to the full QPDFs for $v<1$. As the overlap region shrinks with increasing $v$, larger nucleon boosts are needed to remove the quark
contribution at smaller positive $x_v$. The analytical expansion describes $x_v\to0$ at fixed $v<1$, and its region of validity shrinks as the
PDF limit is approached.

We also compared the CPM and lattice QCD results in
the isovector helicity channel. The observed differences may contain effects absent from the on-shell model, as well as uncertainties in
the lattice extraction, including those associated with
the Fourier reconstruction. They cannot be attributed
entirely to quark off-shellness. The analytical model expressions can complement these studies by making the boost and input dependence
explicit, particularly for the polarized sea in the small-$x_v$ region.

\begin{acknowledgments}
We thank Peter Schweitzer for helpful discussions
and assistance, and Krzysztof Cichy for providing the
lattice data.
This work was supported by the DOE Quark-Gluon Tomography
Topical Collaboration under Award No.~DE-SC0023646.
\end{acknowledgments}

\bibliography{bib}
\end{document}